\documentclass[
    aps,
    prl,
    reprint,
    amsmath,
    amssymb,
    nobalancelastpage,
    groupeaddress
]{revtex4-2}

\usepackage{graphicx}%
\usepackage{dcolumn}%
\usepackage{bm}%
\usepackage{braket}%
\usepackage{amsmath}
\usepackage{xcolor}
\usepackage{tikz}
\usepackage[normalem]{ulem}

\usepackage{xr-hyper}%
\makeatletter
\def\XR@@dURL#1#2#3#4#5\\{%
  \ifx\relax#4\relax
    \unexpanded{{#1}{#2}{#3}{#4}{}}%
  \else
    \unexpanded{{#1}{#2}{#3}{#4}}{\XR@URL}%
  \fi}
\makeatother
\usepackage[colorlinks, citecolor={blue!80!black}, urlcolor={blue!80!black}, linkcolor={red!60!black}]{hyperref}
\usepackage{siunitx}
\usepackage{placeins}

\makeatletter
\newcounter{panel}[figure]
\renewcommand{\thepanel}{\alph{panel}}
\renewcommand{\p@panel}{\the\numexpr\value{figure}+1\relax}

\makeatother
\newcommand{\panel}[1]{\refstepcounter{panel}\label{#1}\textsf{\textbf{\thepanel}}}

\usepackage{cleveref}
\crefname{figure}{Fig.}{Figs.}
\Crefname{figure}{Fig.}{Figs.}
\crefname{panel}{Fig.}{Figs.}
\Crefname{panel}{Fig.}{Figs.}
\crefname{subsection}{Sec.}{Secs.}
\Crefname{subsection}{Sec.}{Secs.}
\crefname{equation}{Eq.}{Eqs.}
\Crefname{equation}{Eq.}{Eqs.}   



\begin{document}

\title{Bulk Subband Driven Magnetic Phase Transitions in Zigzag Graphene Nanoribbons} 

\author{Felix Strohkirch}
\email{f.strohkirch@fz-juelich.de}

\author{Lin Wang}
\email[Contact author: ]{l.wang@fz-juelich.de}

\author{Thomas Luu}
\email{t.luu@fz-juelich.de}
\affiliation{
 Institute for Advanced Simulation (IAS-4), Forschungszentrum J\"ulich, 52425 J\"ulich, Germany
}%

\begin{abstract}
In doped zigzag graphene nanoribbons, the competition between antiferromagnetic (AF) and ferromagnetic (F) inter-edge couplings leads to multiple magnetic phase transitions. Whereas the initial transitions are governed by edge states, wide ribbons show further transitions, so far attributed phenomenologically to inter-edge interference. Within mean-field theory, we show that these are driven by the enhanced occupation of the spin-split F bulk subbands relative to the spin-degenerate AF subbands, setting in near the subband minima. We propose scanning tunneling spectroscopy to detect them. 
\end{abstract}

\maketitle
\textit{Introduction}---Doping-driven switching between antiferromagnetic (AF) and ferromagnetic (F) order is an established goal in two-dimensional magnets, motivated by low-power, voltage-controlled spintronic and memory devices~\cite{matsukura2015controlmagnetismelectric,mak2019probingcontrollingmagnetic}, and has been demonstrated in various low-dimensional systems~\cite{jiang2018controllingmagnetism2d,tan2021gatecontrolledmagneticphase,zhao2025dopinginducedmagneticphase}. 
Zigzag graphene nanoribbons (ZGNRs), for example, offer an intrinsic route to gate-tunable magnetism in graphene~\cite{jung2009carrierdensitymagnetism}, which has been identified as among the most intriguing opportunities for graphene spintronics~\cite{pesin2012spintronicspseudospintronicsgraphene,yazyev2010emergencemagnetismgraphene}.
Such ribbons host nearly flat edge subbands that favor interaction-induced magnetism~\cite{fujita1996peculiarlocalizedstate}, with ferromagnetic correlations along each edge and antiferromagnetic coupling between opposite edges at charge neutrality~\cite{jung2009theoryinteredgesuperexchange}. Understanding how confinement and carrier filling select magnetic order is central to controlling their electronic and spin properties. 

Experiments have connected edge magnetism to both spectroscopic and transport signatures. A width-dependent semiconductor-to-metal transition was interpreted as a change in inter-edge magnetic coupling at room temperature~\cite{magda2014roomtemperaturemagneticorder}. Subsequent dopant-state spectroscopy provided microscopic evidence for exchange polarization associated with zigzag edges~\cite{blackwell2021spin}. More recently, ribbons embedded in hexagonal boron nitride (hBN) exhibited magnetic signals and gate-dependent hysteretic magnetotransport persisting above room temperature~\cite{jiang2025signaturesmagnetismzigzag}. 
These advances motivate a microscopic understanding of the mechanisms that determine the inter-edge order in ZGNRs.

Previous theories have largely attributed magnetic phase transitions in doped ZGNRs to changes in the occupation and coupling of the localized edge subbands~\cite{jung2009carrierdensitymagnetism,bhowmick2013sensoryorganlikeresponsedetermines,chen2017widthtunedmagneticorder}.
Chen~\textit{et al.}~\cite{chen2017widthtunedmagneticorder} showed that in wider doped ribbons the inter-edge order changes not only once but alternates repeatedly between AF and F as the width increases, with a period that shrinks with doping. They attributed these magnetic transitions to Friedel-like oscillations coming from interference between the edge states. They captured this in a phenomenological Landau description with parameters fitted to their mean-field results, which leaves open which electronic subbands carry these oscillations. 

In addition to the edge subbands, the weaker transverse confinement in wide ribbons makes extended bulk subbands accessible as the chemical potential increases. This raises the question of whether the occupation of these bulk subbands is itself what drives the additional transitions, rather than merely coexisting with magnetic order induced by the localized edge subbands.

In this Letter, we show that it is indeed the bulk subbands of wide ZGNRs that drive this sequence of magnetic phase transitions as the chemical potential is increased. These transitions arise from the competition between the spin-split bulk subbands of the ferromagnetic state and the spin-degenerate subbands of the antiferromagnetic state. This bulk-subband mechanism complements the established edge-subband mechanism, providing a more complete microscopic picture of magnetic phase transitions in ZGNRs. Furthermore, we propose scanning tunneling spectroscopy to distinguish AF and F order through their respective single- and double-peak signatures in the differential tunneling conductance.

\textit{Model and methods}---We consider an $N$-ZGNR comprising $N$ zigzag chains parallel to the ribbon axis, each with two atomic rows, one per sublattice~\cite{fujita1996peculiarlocalizedstate,son2006halfmetallicgraphenenanoribbons}. The unit cell contains $2N$ atoms, one per row, indexed by $j=1,2,\dots,2N$. The ribbon width is $W=\sqrt{3} \, Na/2$, where $a = \SI{2.46}{\angstrom}$ is the lattice constant of graphene~\cite{jung2009carrierdensitymagnetism}. Unless stated otherwise, the momentum $k$ along the ribbon is expressed in units of $\pi/a$.

We use the on-site Hubbard model to describe interactions of electrons in ZGNRs
\begin{equation}
\label{eq:hubbard}
    H = -t \sum_{\langle i,l \rangle, \sigma} \left( c_{i \sigma}^\dagger c_{l \sigma} + \mathrm{h.c.} \right) + U \sum_i n_{i \uparrow} n_{i \downarrow},
\end{equation}
where $c_{i \sigma}^{(\dagger)}$ annihilates (creates) an electron with spin $\sigma$ at site $i$, and the number density is $n_{i \sigma} = c_{i \sigma}^\dagger c_{i \sigma}$.
The first term in \cref{eq:hubbard} is the nearest-neighbor tight-binding Hamiltonian $H_\mathrm{tb}$ with hopping amplitude \mbox{$t = \SI{2.7}{\electronvolt}$~\cite{yazyev2010emergencemagnetismgraphene}}, while the second term, proportional to the on-site repulsion $U$, describes the interactions.  
We work in the grand canonical ensemble at temperature $T$, where the chemical potential $\mu$
controls the doping. Band energies are denoted by $\varepsilon$ and, like $\mu$, measured
relative to $U/2$, such that half filling corresponds to $\mu = 0$. Throughout, all energies
are given in units of $t$.

To investigate our many-body system, we employ the \emph{mean-field approximation} in momentum space, 
described in detail in~\cref{sm-supplement:mean-field} of the Supplemental Material (SM)~\cite{supplement}\nocite{nakada1996edgestategraphene,wakabayashi2010electronicstatesgraphene,wurm2009interfacesgraphenenanoribbons,saroka2017opticalselectionrules,son2006energygapsgraphene,clogston1962upperlimitcritical,chandrasekhar1962notemaximumcritical,bardeen1961tunnellingmanyparticlepoint,tersoff1983theoryapplicationscanning,tersoff1985theoryscanningtunneling,fischer2007scanningtunnelingspectroscopy}. 
The mean-field approximation is generally well supported for ZGNRs: it captures the edge magnetism found in quantum Monte Carlo simulations, increasingly so in wide ribbons, where the inter-edge coupling is weak~\cite{feldner2011dynamicalsignaturesedgestate,golor2013quantummontecarlo}, and it also reproduces the experimentally observed width-driven transition from semiconducting to metallic ZGNRs~\cite{magda2014roomtemperaturemagneticorder}.

Due to the transverse confinement, the bands of ZGNRs split into one-dimensional subbands. In the non-interacting case, the two subbands in the center of the spectrum are nearly flat and localized at the edges for momenta around the Brillouin zone boundary $k = \pi / a$~\cite{fujita1996peculiarlocalizedstate}. 
This edge localization persists in the presence of interactions~\cite{Ostmeyer:2024dhw}, so that the edge states dominate the interaction-induced spin polarization and give rise to a finite spin density concentrated at the edges. 
Three magnetic orders compete in energy, labeled following Ref.~\cite{jung2009carrierdensitymagnetism}: the AF order with antiparallel edge magnetizations, spin-degenerate subbands, and a finite energy difference between the edge subbands; the F order with parallel edge magnetizations and a spin-split, gapless band structure; and the paramagnetic (P) order, in which the magnetization vanishes. Band structures as well as the charge and spin densities of the different orders are shown in \cref{sm-fig:magnetic_orders} of the SM~\cite{supplement}.

\begin{figure}[htbp]
    \centering
    \includegraphics[width=\linewidth]{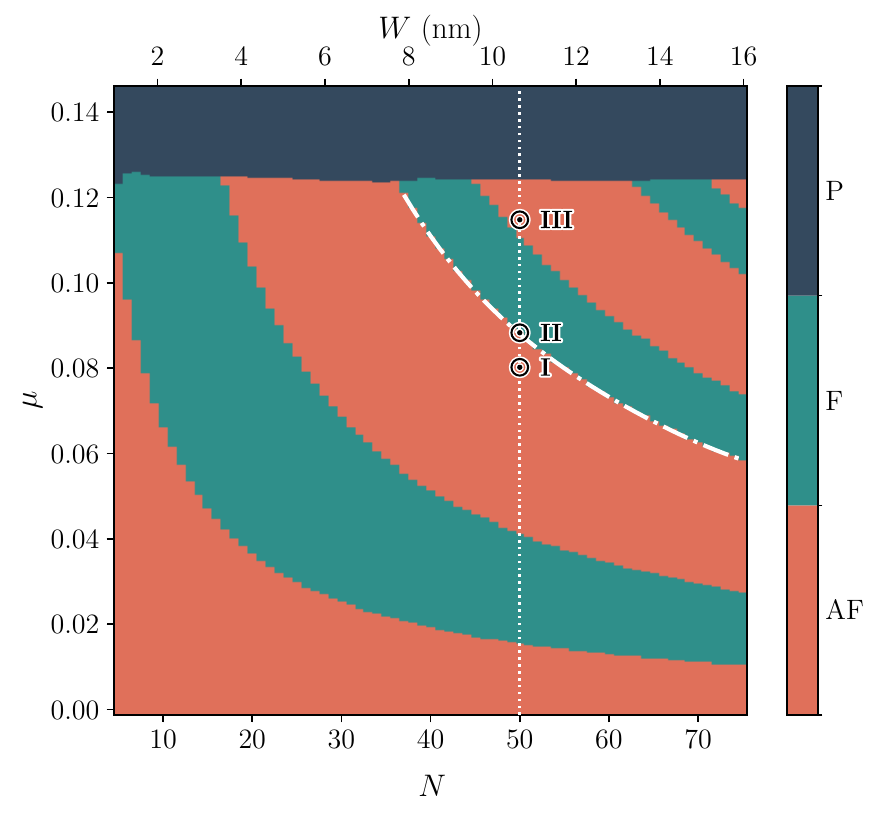}

    \vspace{-0.4cm}
    \caption{Magnetic phase diagram as a function of the chemical potential $\mu$ and the ribbon width, obtained at $U=1.2$ and $T = \SI{0.1}{\kelvin}$.
    The dash-dotted line marks the critical line, above which the magnetic order is determined by the energy contribution of the bulk subbands.
    The markers \textbf{I}--\textbf{III} at $N = 50$ indicate the configurations whose band structures are shown in \cref{fig:band_structures}.}
    \label{fig:phase_diagram_with_bulk}
\end{figure}

\textit{Phase diagram}---We perform a systematic study at various chemical potentials and ribbon widths to obtain the magnetic phase diagram at $T = \SI{0.1}{\kelvin}$, shown in \cref{fig:phase_diagram_with_bulk}. 
Throughout this work, unless stated otherwise, the on-site repulsion is set to $U=1.2$ following the experimental estimate of Ref.~\cite{magda2014roomtemperaturemagneticorder}.
At half filling ($\mu = 0$), we obtain the well-established AF ground state for all widths~\cite{fujita1996peculiarlocalizedstate,lieb1989twotheoremshubbard,feldner2011dynamicalsignaturesedgestate}, stabilized by inter-edge superexchange~\cite{jung2009theoryinteredgesuperexchange}. Independent of the width, increasing $\mu$ first leads to a transition to F order~\cite{jung2009carrierdensitymagnetism,bhowmick2013sensoryorganlikeresponsedetermines,chen2017widthtunedmagneticorder}.
Upon increasing $\mu$ further, this transition is followed by a transition back to AF order in
sufficiently wide ribbons~\cite{jung2009carrierdensitymagnetism,chen2017widthtunedmagneticorder},
before the magnetization eventually vanishes and the ribbon turns paramagnetic.

Above a certain ribbon width, additional transitions between AF and F order occur for $\mu$ beyond the first AF--F--AF sequence~\cite{chen2017widthtunedmagneticorder}, as shown in \cref{fig:phase_diagram_with_bulk} above the dash-dotted line. The band structures of the competing orders reveal that these transitions are closely linked to the bulk subbands, whose role has so far received little attention. To isolate their energy contribution, we evaluate the grand potential of the converged self-consistent solutions on a subset of bands. Successively removing the bulk subbands above the upper edge subband systematically eliminates the additional F regions. Without them, only the first F region remains (see \cref{sm-fig:phase_diagram_without_bulk} of the SM~\cite{supplement}), which therefore does not rely on the energy contribution of the bulk subbands. 
While the bulk subbands only mediate small corrections to the coupling between the edge states at half filling~\cite{koop2015effectivespintheories}, their own band energy becomes the decisive factor for the inter-edge order once they are partially occupied in wide ribbons at sufficiently large $\mu$.
We therefore define the dash-dotted line as the \emph{critical line}, above which the magnetic order is determined by the energy contribution of the bulk subbands, and refer to transitions in the regions above and below it as \emph{bulk-driven} and \emph{edge-driven}, respectively. The two regions differ in the mechanism of the AF--F competition.

\begin{figure*}[htbp]
    \centering
    \begin{tikzpicture}
        \node[anchor=south west, inner sep=0] (img) at (0,0)
            {\includegraphics[width=\textwidth]{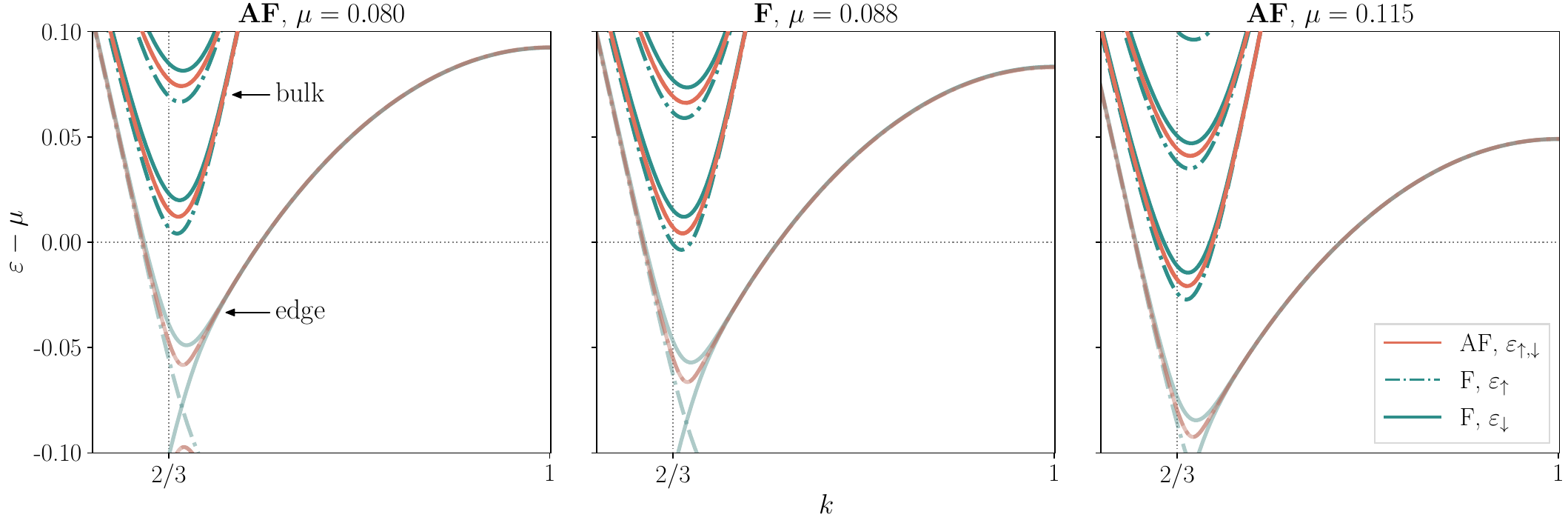}};
        \begin{scope}[x={(img.south east)}, y={(img.north west)}]
            \node[anchor=south west, inner sep=3pt, font=\normalsize] at (0.065, 0.14) {\textbf{I}};
            \node[anchor=south west, inner sep=3pt, font=\normalsize] at (0.385, 0.14) {\textbf{II}};
            \node[anchor=south west, inner sep=3pt, font=\normalsize] at (0.705, 0.14) {\textbf{III}};
        \end{scope}
    \end{tikzpicture}

    \caption{Band structures of a \mbox{50-ZGNR} in AF and F order at the configurations \textbf{I}--\textbf{III} marked in \cref{fig:phase_diagram_with_bulk}, across the second AF--F--AF sequence. The respective ground state is indicated in the panel titles. Edge and bulk
subbands are labeled, with the edge subbands shown in semi-transparent,
grayed colors. With increasing $\mu$, the Fermi level crosses the lower F spin bulk subband first (\textbf{II}), before the AF bulk subbands follow (\textbf{III}), driving the transitions from AF to F and back to AF order. All results are calculated at $U=1.2$ and $T = \SI{0.1}{\kelvin}$.}
    \label{fig:band_structures}
\end{figure*}

In the edge-dominated region, the competition is determined by the occupation of the edge subbands alone~\cite{bhowmick2013sensoryorganlikeresponsedetermines}. Upon increasing $\mu$, the gapless F order accommodates electrons, while the AF order is still gapped. In this way, the F order gains energy until it overcomes the energy advantage of the AF order at half filling~\cite{jung2009carrierdensitymagnetism}. Unless magnetic order is lost first, the AF order returns once the Fermi level crosses the upper AF edge subband. The corresponding band structures in~\cref{sm-fig:AF_vs_F_edge_transition} are discussed in more detail in \cref{sm-supplement:edge_transitions} of the SM~\cite{supplement}.

In the bulk-dominated region, the bulk subbands are spin-split in F order. 
As the effective model introduced below shows, this splitting is induced by the spin density carried by the edge states and therefore persists only as long as $\mu$ lies below the onset of the P order. 
This onset is approximately independent of the width, since the magnetic order is lost once $\mu$ approaches the top of the upper spin branch of the edge subbands, whose maximal splitting in the flat-band region between the Dirac points is set by $U$ due to the localization of the edge states. This agrees with the expectation that spin splitting in graphene nanoribbons occurs only within the energy window of the edge states~\cite{ferrer2026lowenergymodeldoped}.
Whether a bulk subband becomes accessible before this onset is instead decided by the transverse confinement. Since the bulk states extend across the ribbon, the energy spacing of the bulk subbands scales inversely with the
width~\cite{brey2006electronicstatesgraphene}, which carries over to the mean-field subbands
(see \cref{sm-supplement:phase_diagram_discussion} of the SM~\cite{supplement}). 
Only in wide ribbons do edge and bulk subbands therefore overlap spectrally, so that the bulk subbands are spin-split by the spin density of the edge states and can become occupied before the magnetic order is lost, as illustrated in \cref{sm-fig:band_comparison_width} of the SM~\cite{supplement}.

Because of this splitting, the minimum of the lower F spin subband lies below its spin-degenerate AF counterpart and is occupied first. Once $\mu$ exceeds this minimum, filling the subband allows the F order to overcome its energy disadvantage relative to the AF order. In narrow ribbons, the strong confinement pushes all bulk subbands above the energy window of the edge states, so that they remain unoccupied as long as the magnetic order persists and the bulk-driven transitions are absent.

\Cref{fig:band_structures} illustrates a bulk-driven transition using the band structures of a \mbox{50-ZGNR} at three configurations marked in \cref{fig:phase_diagram_with_bulk}, across the second AF--F--AF sequence. At $\mu = 0.080$ (\textbf{I}), no bulk states are occupied in either order, and the ground state is AF. At $\mu = 0.088$ (\textbf{II}), the Fermi level intersects the lower F spin subband, whereas the AF bulk subbands remain empty, and the ground state turns F. At $\mu = 0.115$ (\textbf{III}), the AF bulk subbands are occupied as well, and the ribbon returns to AF order. For all widths, the onsets of the additional, bulk-driven F regions lie between the two minima, just above the minimum of the lower F spin subband, as shown in~\cref{sm-fig:phase_diagram_shape} of the SM~\cite{supplement}. Both minima, and thus the bulk-driven onsets, scale as $W^{-1}$, like the bulk subband spacing. 
These transitions persist at room temperature at the mean-field level, and their number increases for a larger interaction strength, which extends the magnetic order to larger $\mu$, as shown in \cref{sm-fig:results_Ut1p20_T300K,sm-fig:results_Ut2p00_T300K} of the SM~\cite{supplement}.

\textit{Effective model}---To understand intuitively why the bulk subbands are spin-split in F order but not in AF order, we use an effective two-level model. Such models have thus far been used to describe the magnetism of graphene zigzag edges, reducing the problem to a pair of edge states~\cite{fernandez-rossier2008predictionhiddenmultiferroic,jung2009theoryinteredgesuperexchange,jung2011nonlocalexchangeeffects,garcia-fuente2023fullanalyticalsolution}. Bulk states have been included in an analytical mean-field solution for finite 
graphene flakes, where their energies shift depending on spin in F 
order~\cite{ferrer2025solutionmeanfieldhubbard}. Here we extend the two-level description to the bulk subbands and show, using symmetry considerations, that it yields the features of the band structures in AF and F order that underlie the bulk-driven transitions.
Let $\ket{p}$ and $\ket{p^\prime}$ be non-interacting eigenstates at a momentum $k$ with energies $\varepsilon_0$ and $-\varepsilon_0$. The chiral symmetry of the nearest-neighbor tight-binding Hamiltonian on the bipartite honeycomb lattice~\cite{asboth2016shortcoursetopological,ryu2002topologicaloriginzeroenergy} guarantees that such pairs exist for every band. Their wave functions only differ by a sublattice-dependent sign $\psi_{p^\prime}(j) = \pm \psi_p(j)$, where $\psi_p(j)= \braket{j|p}$. Projecting the mean-field Hubbard Hamiltonian in \cref{sm-eq:H_mf} of the SM~\cite{supplement} onto the subspace spanned by $\ket{p}$ and $\ket{p^\prime}$ yields 
\begin{equation}
    H_{\mathrm{eff},\sigma} =
        \begin{pmatrix}
        \varepsilon_0 + \Delta_n - \sigma\Delta_m & \sigma t_{\mathrm{eff}} \\
        \sigma t_{\mathrm{eff}} & -\varepsilon_0 + \Delta_n - \sigma\Delta_m
        \end{pmatrix},
\end{equation}
with
\begin{equation}
\label{eq:overlaps}
\begin{gathered}
\Delta_n = \frac{U}{2}\sum_j \langle n_j\rangle |\psi_p(j)|^2, \\
\Delta_m = \frac{U}{2}\sum_j \langle m_j\rangle |\psi_p(j)|^2, \\
t_{\mathrm{eff}} = -\frac{U}{2}\sum_j \langle m_j\rangle \psi_p^*(j)\psi_{p'}(j),
\end{gathered}
\end{equation}
and eigenvalues
\begin{equation}
\label{eq:eff_energies}
\varepsilon_{\pm,\sigma} = \Delta_n - \sigma\Delta_m \pm \sqrt{\varepsilon_0^2 + t_{\mathrm{eff}}^2}.
\end{equation}
Both $\Delta_m$ and $t_\mathrm{eff}$ are set by the weight of $\ket p$ on the edge rows, where the spin density is concentrated. This weight is large for the localized edge states but small for the extended bulk states, so that $\varepsilon_0 \ll \Delta_m, t_\mathrm{eff}$ for edge states and $\varepsilon_0 \gg \Delta_m, t_\mathrm{eff}$ for bulk states. For the non-interacting states, $|\psi_p(j)|^2$ is symmetric with respect to the ribbon center, whereas $\psi_p^*(j) \psi_{p^\prime}(j)$ is antisymmetric, since the two edges terminate on different sublattices.\footnote{Inversion combined with complex conjugation of the momentum-space tight-binding Hamiltonian leaves each $k$ invariant and is a symmetry of the non-interacting ribbon, so that $|\psi_p(j)|^2$ is symmetric. Since this operation also exchanges the sublattices, the product $\psi_p^*(j) \psi_{p^\prime}(j) = \pm |\psi_p(j)|^2$ changes sign.} Consequently, the parity of the spin density $\langle m_j \rangle$ determines whether $\Delta_m$ or $t_\mathrm{eff}$ vanishes.

In AF order, $\langle m_j \rangle$ is antisymmetric, so that $\Delta_m = 0$ while $t_\mathrm{eff}$ is finite. The subbands thus remain spin-degenerate, and an effective coupling pushes the non-interacting states apart, increasing their splitting from $2 \varepsilon_0$ to $2 \sqrt{\varepsilon_0^2 +  t_\mathrm{eff}^2}$. For the edge subbands, this opens the band gap at half filling~\cite{fernandez-rossier2008predictionhiddenmultiferroic,jung2009theoryinteredgesuperexchange}, whereas for the bulk subbands it only constitutes a second-order correction of about $t_\mathrm{eff}^2 / \varepsilon_0$.  In F order, $\langle m_j \rangle$ is symmetric, so that $t_\mathrm{eff} = 0$ and the spin density no longer acts as an effective coupling but as a spin-dependent potential, which spin-splits the subbands by $2 \Delta_m$. For the edge subbands, this makes the two spin branches cross and renders the ribbon metallic, even at half filling~\cite{jung2009theoryinteredgesuperexchange,jung2009carrierdensitymagnetism}. For the bulk subbands, the splitting is small compared to the non-interacting energies and first order in $\Delta_m$, so that each subband splits into two separate spin branches that do not cross.

In both orders, the charge density only shifts the bands through $\Delta_n$, while the spin density determines their splitting. Since $\Delta_m$ arises from the spin density concentrated on the edge rows, the effective model confirms that the spin density carried by the edge states spin-splits not only the edge subbands but also the bulk subbands in F order, whereas all subbands remain spin-degenerate in AF order. The qualitative structure of all subbands in the two orders is thus fixed by the chiral symmetry of the lattice, the parity of the spin density, and the localization of the non-interacting states, independent of the width and the details of the self-consistent solutions. Consequently, all bulk subbands that become accessible below the onset of the P order share the same structure, and each of them gives rise to its own AF--F--AF sequence. With a width-independent onset of the P order and a bulk subband spacing that scales as $W^{-1}$ (see \cref{sm-supplement:phase_diagram_discussion} of the SM~\cite{supplement}), wider ribbons accommodate more accessible bulk subbands and hence more bulk-driven transitions, in agreement with Ref.~\cite{chen2017widthtunedmagneticorder}.

\begin{figure}[htbp]
    { \raggedright
    \panel{fig:dIdV_F}\\[0pt]
    \includegraphics[width=\linewidth]{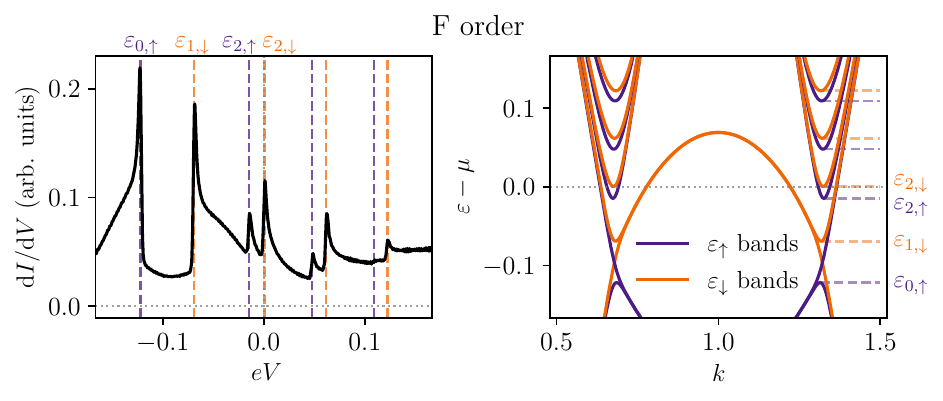}
    \vspace{-0.2cm}
    \panel{fig:dIdV_AF}\\[0pt]
    \includegraphics[width=\linewidth]{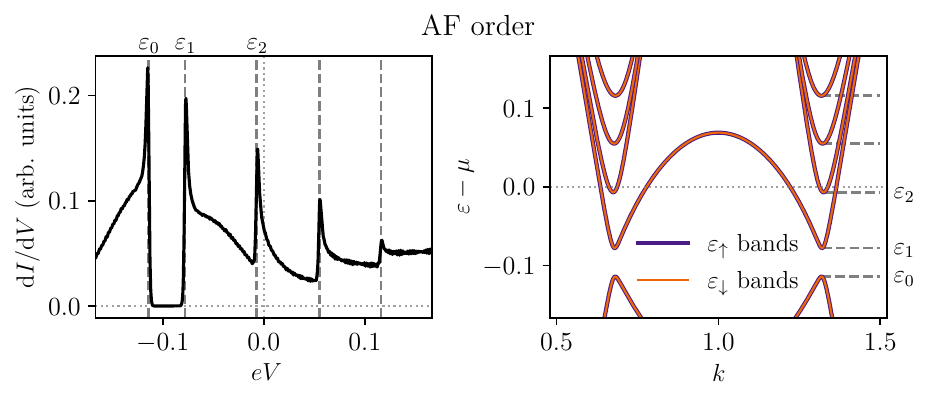}
    \par}

    \vspace{-0.4cm}
    \caption{$\mathrm{d} I /\mathrm d V$ spectra of a \mbox{50-ZGNR} at $T = \SI{20}{\kelvin}$, $U=1.2$, and $\mu = 0.1$ on row 11 in F order (\textbf{a}) and AF order (\textbf{b}). The left panels show the spectra and the right panels the corresponding band structures, with dashed lines connecting the subband extrema to the resulting peaks. In F order, the spin-split subbands give rise to double peaks, labeled $\varepsilon_{n,\sigma}$, with subband index $n$ and spin $\sigma$, whereas the spin-degenerate bands of the AF order yield single peaks $\varepsilon_n$. In addition, the gap between the edge subbands in the AF order appears as a region of vanishing $\mathrm{d}I/\mathrm{d}V$ below the Fermi level, where the F spectrum remains finite.}
    \label{fig:dIdV_measurement}
\end{figure}

\textit{Discussion}---The inter-edge order leaves characteristic signatures in scanning tunneling spectroscopy (STS). \Cref{fig:dIdV_measurement} shows idealized differential conductance $\mathrm d I / \mathrm d V$ spectra of a \mbox{50-ZGNR} at $\mu = 0.1$, obtained as described in \cref{sm-supplement:STS} of the SM~\cite{supplement}. Here, $\mu$ lies within the bulk subbands, so that the ribbon is metallic in both orders. In AF order, the gap between the edge subbands persists below the Fermi level.
In F order, the spin-split bulk subband minima produce double peaks, whereas the AF minima yield single peaks. The peak positions thus mark the subband minima, and the peak shape, together with the gap between the edge subbands, identifies the order. Spectra recorded while tuning $\mu$ by a gate would show whether the order changes as $\mu$ reaches a subband minimum. Resolving the double peaks requires low temperatures and suitable tip positions (see \cref{sm-supplement:STS} of the SM~\cite{supplement}). 

Previous STS measurements have indicated a width-driven AF--F transition in doped ZGNRs~\cite{magda2014roomtemperaturemagneticorder}, resolved exchange-split dopant states~\cite{blackwell2021spin}, and detected the spin polarization of edge states~\cite{brede2023detectingspinpolarizationedge}. On metal substrates, however, hybridization broadens the ribbon states~\cite{blackwell2021spin}, and the substrate fixes the filling~\cite{magda2014roomtemperaturemagneticorder}. An electronic decoupling of the ribbon, for example induced by the tip~\cite{blackwell2021spin}, is thus needed to resolve the double peaks, whereas tuning $\mu$ requires a gateable ribbon on an insulating substrate. ZGNRs embedded in hBN can be gated in that way. Their magnetoresistance changes with gate voltage, which has been interpreted in terms of antiferromagnetically coupled edges with a gate-dependent coupling strength~\cite{jiang2025signaturesmagnetismzigzag}. Unlike in decoupled ribbons, their edges are bonded to boron and nitrogen, which renders the AF edge bands half-semimetallic and makes the ribbon ferrimagnetic already upon weak
doping~\cite{tepliakov2023dirachalfsemimetallicityantiferromagnetism}, so that the STS signatures may require adaptation. 

Beyond STS, the bulk-driven transitions could be detected and exploited by spin-resolved transport. Based on the edge-driven transition, a magnetic phase-transition transistor has been proposed within mean-field theory, in which the current is switched on at the transition and its spin polarization is subsequently tuned by the gate~\cite{vancso2017magneticphasetransitiongraphene}. The bulk-driven transitions would instead switch the spin polarization of a current that flows in both orders. Since the magnetic anisotropy of graphene edges is weak~\cite{yazyev2008magneticcorrelationsgraphene}, the direction of the magnetization, and thus the sign of the polarization, would need to be pinned in either case. This can be achieved, for example, by a bias field, a magnetic substrate~\cite{brede2023detectingspinpolarizationedge}, or a ferromagnetic contact.

Chen~\textit{et al.}~\cite{chen2017widthtunedmagneticorder} emphasized the dependence of the transitions between AF and F order on the width, which is fixed at fabrication, although their phase diagram shows that the transitions also occur at fixed width as the doping is varied. Having identified the occupation of the bulk subbands as their origin, we find that each bulk-driven F region sets in just above a bulk subband minimum. The chemical potential, which sets the doping and can be tuned in situ, therefore gives direct control over the inter-edge coupling, which can be switched within a single device by a gate voltage, with the STS signatures above identifying the subband at which each switch occurs. 

\textit{Conclusion}---We have shown that in ZGNRs at finite chemical potential, the occupation of bulk subbands drives transitions between AF and F inter-edge order beyond the initial edge-driven transitions. Their origin lies in the spin splitting of the bulk subbands in F order, caused by the spin density carried by the edge states, while all bands remain spin-degenerate in AF order. Each bulk subband adds a further AF--F--AF sequence as the chemical potential sweeps across its minima in the two orders. These transitions occur at chemical potentials that scale as $W^{-1}$, whereas magnetism vanishes at a width-independent chemical potential, so their number grows with the width. The same picture accounts for the width-tuned transitions at fixed doping and predicts STS signatures that distinguish the two orders at each bulk subband minimum. Whether these transitions persist beyond mean-field theory, in particular against fluctuations of the edge magnetization in wide ribbons, remains to be tested.

\begin{acknowledgments}
This work was funded in part by the Deutsche Forschungsgemeinschaft (DFG, German Research Foundation) as part of the CRC 1639 NuMeriQS--project no.~511713970. We gratefully acknowledge the computing time granted by the JARA Vergabegremium and provided on the JARA Partition part of the supercomputer JURECA at Forschungszentrum Jülich~\cite{jureca-2021}.
\end{acknowledgments}

\bibliography{references_abbrev}
\end{document}


\author{Felix Strohkirch}
\email{f.strohkirch@fz-juelich.de}

\author{Lin Wang}
\email[Contact author: ]{l.wang@fz-juelich.de}

\author{Thomas Luu}
\email{t.luu@fz-juelich.de}
\affiliation{
 Institute for Advanced Simulation (IAS-4), Forschungszentrum J\"ulich, 52425 J\"ulich, Germany
}%

\title{Bulk Subband Driven Magnetic Phase Transitions in Zigzag Graphene Nanoribbons \\
-- Supplemental Material --}

\maketitle
This Supplemental Material provides additional results complementing the main text. \Cref{supplement:mean-field} presents the mean-field approximation of the Hubbard Hamiltonian and the self-consistent equations. 
\Cref{supplement:magnetic_orders} characterizes the competing magnetic orders by their band structures as well as their charge and spin densities. 
\Cref{supplement:wavefunction} shows that the bulk states at the subband minima extend across the ribbon. 
\Cref{supplement:edge_transitions} discusses the edge-driven transitions based on the band structures at low chemical potential, analogous to the discussion of the bulk-driven transitions in the main text. 
\Cref{supplement:band_structures_width} shows band structures for ZGNRs of increasing width, illustrating the spectral overlap required for the existence of bulk-driven transitions.
In \cref{supplement:phase_diagram_discussion}, the scaling of the onsets of the F regions with the ribbon width is derived using the effective model and compared to the onsets obtained from the full mean-field results. In addition, these considerations explain why the onset of the P order is width-independent. 
\Cref{supplement:AF_F_difference} presents the phase diagram without bulk contributions and the grand potential difference between AF and F order for the parameters used throughout the main text. 
\Cref{supplement:results_U1p20_T300K} shows results at room temperature and for a larger interaction strength than used in the main text. \Cref{supplement:STS} discusses the proposed idealized scanning tunneling spectroscopy, including the temperature and row dependence of the differential conductance.

Notation and parameters follow the main text. All energies are given in units of the hopping amplitude $t = \SI{2.7}{\electronvolt}$~\cite{yazyev2010emergencemagnetismgraphene}. Unless stated otherwise, the on-site repulsion is set to $U=1.2$, and momenta $k$ are given in units of $\pi / a$, where $a = \SI{2.46}{\angstrom}$~\cite{jung2009carrierdensitymagnetism} is the lattice constant of graphene.

\subsection{Mean-field theory}
\label{supplement:mean-field}

We perform a \emph{mean-field approximation} of the Hubbard Hamiltonian in \cref{main-eq:hubbard} of the main text, restricted to collinear spins by decoupling the interaction in the number density, $n_{i \sigma} = \langle n_{i \sigma} \rangle + \delta n_{i \sigma}$, and neglecting terms quadratic in the fluctuations. This yields the mean-field Hubbard Hamiltonian
\begin{equation}
\label{eq:H_mf}
\begin{split}
        H_\mathrm{MF} = {}&H_\mathrm{tb}
        + \frac{U}{2} \sum_{i, \sigma} \big(\langle n_i \rangle - \sigma \langle m_i \rangle \big) n_{i \sigma} \\ &+ \frac{U}{4} \sum_i \big(\langle m_i \rangle^2 - \langle n_i \rangle^2 \big),
\end{split}
\end{equation}
where $\sigma = \pm 1$ for spin up and down, respectively. At site $i$, the charge density $\langle n_i \rangle = \sum_\sigma \langle n_{i \sigma} \rangle$ and the spin density $\langle m_i \rangle = \sum_\sigma \sigma \langle n_{i \sigma} \rangle$ are determined self-consistently. 
We impose periodic boundary conditions over $N_{\mathrm{u}}$ longitudinal unit cells, which yield $N_{\mathrm{u}}$ discrete momenta $k$ along the ribbon. 
Owing to the translational invariance of the ribbon along its axis, the charge and spin densities, $\langle n_j \rangle = \langle n_{j \uparrow} \rangle + \langle n_{j \downarrow} \rangle$ and $\langle m_j \rangle = \langle n_{j \uparrow} \rangle - \langle n_{j \downarrow} \rangle$, are equal for all sites of the same row $j$, where $j = 1, \dots, 2N$, and the mean-field Hamiltonian in \cref{eq:H_mf} becomes block-diagonal in momentum space:
\begin{equation}
\begin{split}
    H_\mathrm{MF} = &-t \sum_{k, \sigma} \sum_{j=1}^{2N - 1} \left( 
    \gamma_j(k) \, c_{k j \sigma}^\dagger c_{k, j+1, \sigma} + \mathrm{h.c.} \right) + \frac{U}{2} \sum_{k, j, \sigma} \big(\langle n_j \rangle - \sigma \langle m_j \rangle \big) n_{kj \sigma} + \frac{N_\mathrm{u} U}{4} \sum_j \left( \langle m_j \rangle^2 - \langle n_j \rangle^2 \right),
\end{split}
\end{equation}
where $\gamma_j(k) = 1 + e^{-ika}$ if $j$ is odd and $\gamma_j(k) = 1$ if $j$ is even. The operator $c_{kj \sigma} = N_\mathrm{u}^{-1/2} \sum_m e^{-ikma} c_{mj\sigma}$ annihilates an electron with spin $\sigma$ and momentum $k$ on row $j$, with $c_{mj \sigma}$ acting on row $j$ of unit cell $m$, and $n_{kj \sigma} = c^\dagger_{kj \sigma} c_{kj \sigma}$.
Diagonalization at each momentum point $k$ and spin $\sigma$ yields eigenvectors with components $\psi_{k n \sigma}(j)$ on row $j$ and eigenenergies $\varepsilon_{k n \sigma}$, where $n$ labels the subbands. 
We work in the grand canonical ensemble at temperature $T$, where the chemical potential $\mu$ controls the doping. 
Both $\mu$ and $\varepsilon_{k n \sigma}$ are measured
relative to $U/2$, such that half filling corresponds to $\mu = 0$, and owing to particle--hole
symmetry, we restrict the analysis to $\mu \geq 0$. The charge and spin densities are determined by iterative updates from the self-consistent equations 
\begin{equation}
    \langle n_{j \sigma} \rangle = \frac{1}{N_\mathrm{u}} \sum_{k, n} |\psi_{k n \sigma}(j)|^2 f(\varepsilon_{k n \sigma} - \mu).
\end{equation}
Here, $f(\varepsilon - \mu) = \left(e^{\beta(\varepsilon - \mu)} + 1 \right)^{-1}$ is the Fermi function, and $\beta = 1 / (k_\mathrm{B} T)$ is the inverse temperature. The grand potential of a converged solution reads 
\begin{equation}
    \Omega = - \frac{1}{\beta} \sum_{k, n, \sigma} \ln \left(1 + e^{-\beta(\varepsilon_{k n \sigma} - \mu)} \right) + \frac{N_\mathrm{u} U}{4} \sum_j \left( \langle m_j \rangle^2 - \langle n_j \rangle^2 \right).
\end{equation}
If multiple solutions are found from different initial
conditions, the one with the lowest grand potential is
classified as the ground-state solution. The results in the main text are obtained at a low temperature of $T = \SI{0.1}{\kelvin}$. The temperature is chosen finite to improve the convergence of the self-consistent calculations, but close to zero, where thermal effects are small and the magnetic order is most stable.

\subsection{Characteristics of the magnetic orders}
\label{supplement:magnetic_orders}
\begin{figure}[h]
    \centering
    \begin{minipage}{0.6 \textwidth}
    \includegraphics[width=\linewidth]{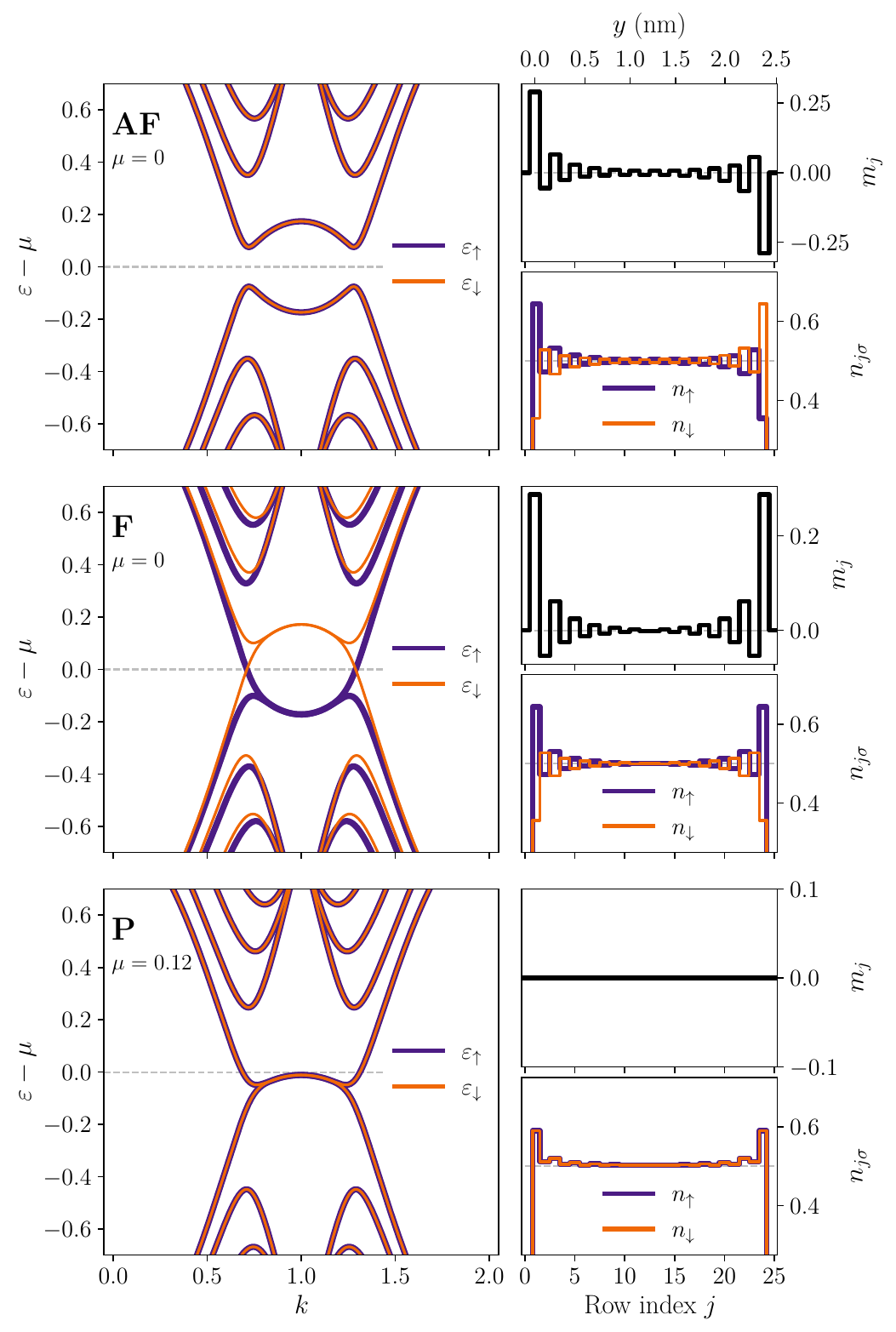}
    \caption{Self-consistent mean-field solutions of a \mbox{12-ZGNR} at $T = \SI{0}{\kelvin}$ in AF order (top row, $\mu = 0$), F order (center row, $\mu = 0$), and P order (bottom row, $\mu = 0.12$). Left: spin-resolved band structures. Right: spin densities $\langle m_j \rangle$ (upper panels) and spin-resolved electron densities $\langle n_{j \sigma} \rangle$ (lower panels) as functions of the row index $j$ (bottom axis) and the position $y$ across the ribbon (top axis). At $\mu = 0$, the F solution is metastable and higher in grand potential than the AF ground state.}
    \label{fig:magnetic_orders}
    \end{minipage}
\end{figure}

In mean-field theory, different solutions of the self-consistent equations yield distinct magnetic orders with characteristic band structures as well as charge and spin densities, as shown in \cref{fig:magnetic_orders}. 
The \emph{antiferromagnetic (AF) order} (top row) exhibits an antisymmetric spin density under inversion of the ribbon, which maps one edge onto the other, and spin-degenerate subbands. The interactions induce a splitting of the formerly flat edge subbands, which opens up a band gap at the Fermi level at half filling. In contrast, the spin density in the \emph{ferromagnetic (F) order} (center row) is symmetric, yielding spin-split subbands and a gapless band structure. 
In the \emph{paramagnetic (P) order} (bottom row), the magnetization vanishes and the band structure is spin-degenerate and gapless. It emerges as the ground state at sufficiently large chemical potentials, once the edge states are nearly filled. In a few cases at nonzero chemical potential, the self-consistent calculation converges to a ferromagnetic solution with strongly broken charge symmetry, similar to the Fb solution reported in Ref.~\cite{jung2009carrierdensitymagnetism}. Since these instances are rare and our focus lies on the competition between AF and F order, we do not consider them further. Solutions with only slight asymmetries in the charge or spin density are classified as AF or F according to the relative orientation of the edge magnetizations.
 
\subsection{Wave functions at the bulk subband minimum}
\label{supplement:wavefunction}

\begin{figure}[htbp]%
    {
    \begin{minipage}[c]{0.9\linewidth}%
        \raggedright
        \panel{fig:wavefn_profile_F}\\[0pt]
        \includegraphics[width=\linewidth]{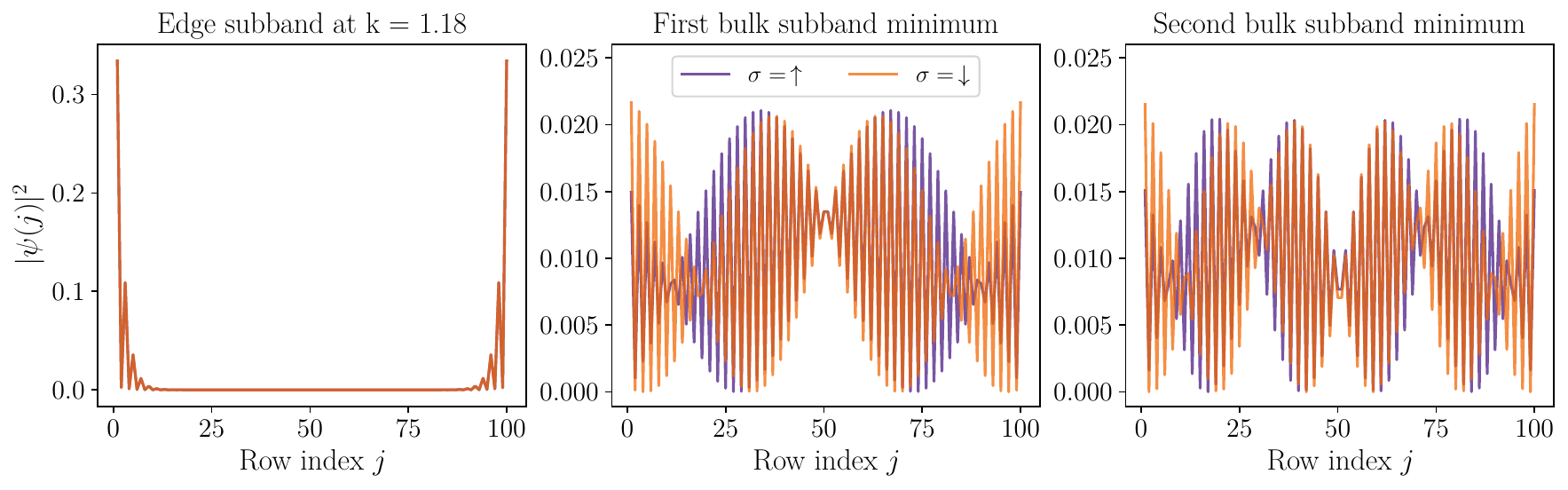}
    \end{minipage}\hfill%
    \begin{minipage}[c]{0.9\linewidth}%
        \raggedright
        \panel{fig:wavefn_profile_AF}\\[0pt]
        \includegraphics[width=\linewidth]{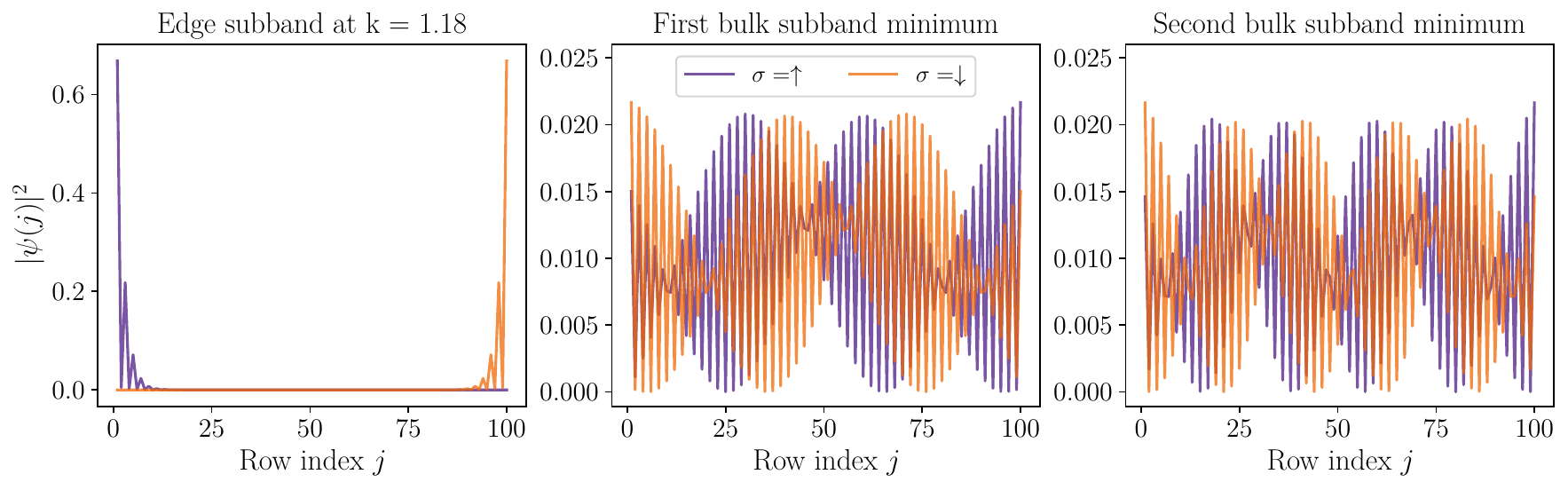}
    \end{minipage}
\par}

    \vspace{-0.2cm}
    \begin{minipage}[c]{0.9 \linewidth}
    \caption{Probability densities $|\psi_{kn\sigma}(j)|^2$ on row $j$ for spin up 
            (purple) and spin down (orange) in (\textbf{a}) F and (\textbf b) AF order, for a 50-ZGNR at $\mu = 0$. Left: state of the lower edge subband at 
            $k = 1.18$. Center and right: states at the minima of the first and second 
            bulk subbands. In F order, the densities of both spins nearly coincide and are symmetric 
            under inversion, with the edge state having finite amplitude on both edges. In AF order, the 
            edge states of opposite spin are localized on opposite edges, and the bulk 
            densities of the two spins are mirror images of each other. Since consecutive rows 
            belong to alternating sublattices, the bulk densities alternate between two envelopes, one for each sublattice.} 
        \label{fig:wavefn_profiles}
    \end{minipage}

\end{figure}

In \cref{fig:wavefn_profiles}, we show the probability densities $|\psi_{k n \sigma} (j)|^2$ on row $j$ of states at the first and second bulk subband minima for both the AF and F orders, together with edge states of the lower edge subband (left panels). As introduced in \cref{supplement:mean-field}, $k$ is the momentum, $\sigma$ the spin, and $n$ the subband index. 

Their structure can be understood from the effective model introduced in the main text. There, a mean-field state is a superposition of a non-interacting state $\ket p$ and its negative-energy partner $\ket{p^\prime}$, which share the same spatial profiles and differ only by a sublattice-dependent sign due to the chiral symmetry of the tight-binding Hamiltonian. The spatial profiles are therefore inherited from the non-interacting ribbon, explaining both the exponential decay of the edge states toward the bulk~\cite{fujita1996peculiarlocalizedstate, nakada1996edgestategraphene} and the extension of the bulk states across the full ribbon~\cite{brey2006electronicstatesgraphene,wakabayashi2010electronicstatesgraphene}. The interaction only redistributes weight between the two sublattices by mixing $\ket p$ and $\ket{p^\prime}$ through $\sigma t_\mathrm{eff}$ and thus retains the number of nodes of the non-interacting states. Admixtures of other subbands, which would alter the nodal structure, are not captured by the effective model. That the mean-field states in \cref{fig:wavefn_profiles} retain the nodal structure of the non-interacting ribbon shows that such admixtures remain small.

In F order (\cref{fig:wavefn_profile_F}), $t_\mathrm{eff}$ vanishes, so the non-interacting partners do not mix. The spin dependence of the densities visible for the bulk states stems from the admixture of other subbands mentioned above, which lies beyond the effective model. 
In AF order (\cref{fig:wavefn_profile_AF}), the effect of the mixing of non-interacting partners depends on its strength relative to the non-interacting energy $\varepsilon_0$. For the edge states, $\varepsilon_0$ is exponentially small and the mixing is nearly complete, so each spin occupies a single sublattice. Since the two edges terminate on different sublattices, spin up and spin down are localized on opposite edges. This gives rise to the antisymmetric spin density of the AF order, in contrast to the symmetric one of the F order. For the bulk states, $|t_\mathrm{eff}| \ll \varepsilon_0$, so the mixing only causes a slight asymmetry. Since $\sigma t_\mathrm{eff}$ changes sign with the spin, the two spins shift weight to opposite sublattices, and the AF spin-resolved probability densities are not individually symmetric. Only inversion combined with a spin flip is a symmetry of the AF order, so that $|\psi_{kn \uparrow}(j)|^2$ and $|\psi_{kn \downarrow}(j)|^2$ are mirror images of each other. 

Since consecutive rows belong to alternating sublattices, the probability density of the bulk states alternates between two sublattice envelopes, which vary slowly across the ribbon. For the $n$-th bulk subband, each envelope has $n$ nodes~\cite{brey2006electronicstatesgraphene,wakabayashi2010electronicstatesgraphene}, and the two sets of nodes are interleaved. The probability density pinches wherever the magnitudes of both envelopes coincide, which happens $2n + 1$ times across the ribbon. 

\subsection{Edge-driven transitions}
\label{supplement:edge_transitions}
\begin{figure}[htbp]
    \centering
    \begin{minipage}{\textwidth}
            \includegraphics[width=\linewidth]{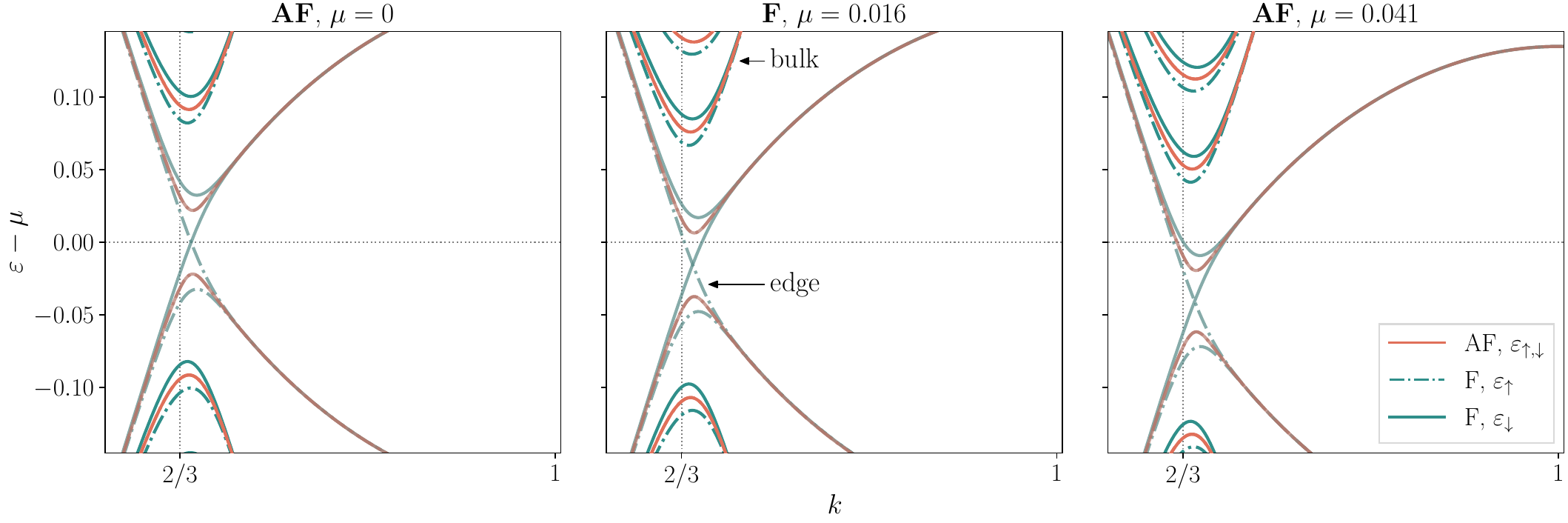}
            \caption{Band structures of a \mbox{50-ZGNR} in AF and F order at $\mu = 0$ (left), $0.016$ (center), and $0.041$ (right), across the first AF--F--AF sequence; the respective ground state is indicated in the panel titles. Edge and bulk
subbands are labeled, with the edge subbands shown in semi-transparent,
grayed colors. At $\mu = 0$, only the gapless edge subbands in F order cross the Fermi level. Their filling upon increasing $\mu$ drives the first AF-to-F transition, which occurs for all ribbon widths (\cref{main-fig:phase_diagram_with_bulk} of the main text). Upon further increasing $\mu$, the Fermi level also reaches the AF edge subbands above the gap, and the ribbon returns to AF order.}
            \label{fig:AF_vs_F_edge_transition}
    \end{minipage}
\end{figure}

The phase diagram in \cref{main-fig:phase_diagram_with_bulk} of the main text shows a first transition from AF to F order for all ribbon widths, which is exclusively driven by the occupation of edge subbands. It is followed by a transition back to AF order, unless the magnetic order is lost first. We illustrate the corresponding band structures in \cref{fig:AF_vs_F_edge_transition} for the same \mbox{50-ZGNR} as considered for the bulk-driven transitions in \cref{main-fig:band_structures} of the main text. At half filling, the ground state is AF. Since the Fermi level lies within the band gap of AF order (left panel), increasing $\mu$ initially leaves the occupation of the AF subbands unchanged, whereas the gapless F order accommodates additional electrons. This energetically favors the F order and drives the transition from AF to F order, as shown for $\mu = 0.016$ (center panel). Upon further increasing $\mu$, the Fermi level reaches the AF edge subbands above the gap, so that the AF order can accommodate electrons as well, and the ribbon eventually returns to AF order, as shown for $\mu = 0.041$ (right panel). 

\subsection{Band structures for ZGNRs of different width}
\label{supplement:band_structures_width}

\begin{figure}[htbp]
    \centering
    \begin{minipage}{\linewidth}
        \includegraphics[width=\linewidth]{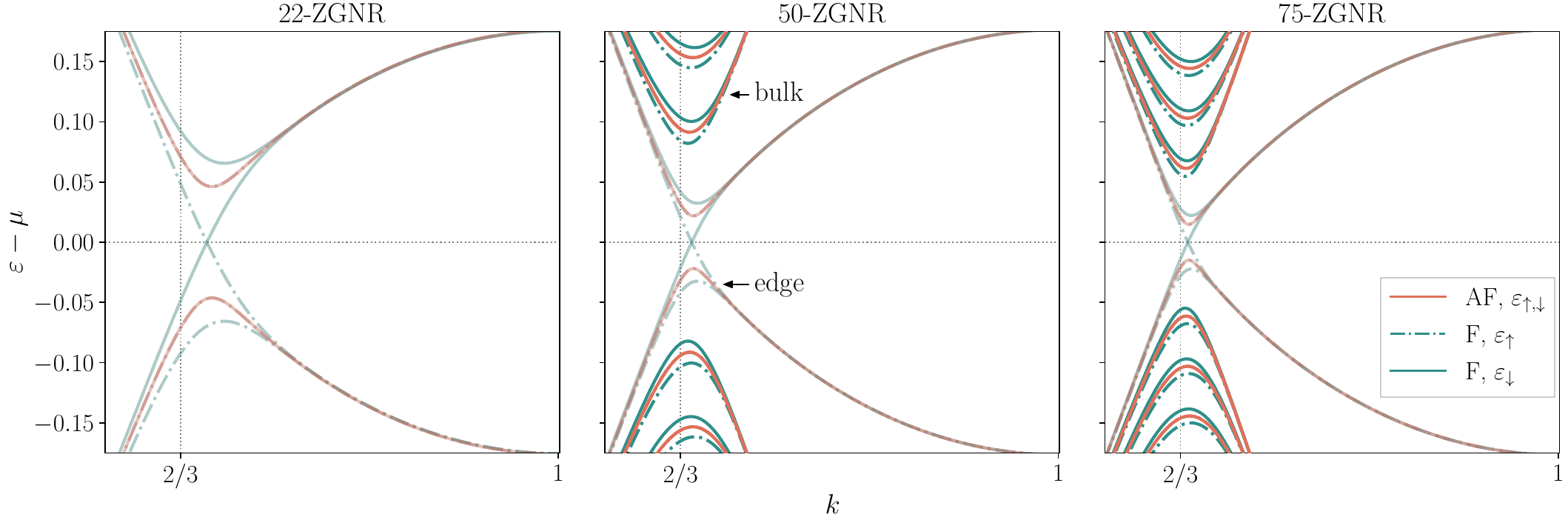}
    \end{minipage}

    \caption{Band structures in AF and F order at half filling for \mbox{$N$-ZGNRs} with \mbox{$N=22, 50$}, and $75$ at $T = \SI{0.1}{\kelvin}$. Edge and bulk
subbands are labeled, with the edge subbands shown in semi-transparent,
grayed colors. The subband spacing decreases with increasing width, so that edge and bulk subbands overlap spectrally in wide ribbons.}
    \label{fig:band_comparison_width}
\end{figure}

In the main text, we identify the reduced transverse confinement in wide ribbons as a requirement for the bulk-driven transitions. Only then do the bulk and edge subbands overlap and can bulk states become occupied before the magnetic order is lost. We illustrate the resulting reduced subband spacing in \cref{fig:band_comparison_width} at half filling. A more thorough discussion of the scaling of the subband spacing with the ribbon width is presented in \cref{supplement:phase_diagram_discussion}.

\subsection{Shape of the phase boundaries}
\label{supplement:phase_diagram_discussion}

\begin{figure}[htbp]
    \centering
    \begin{minipage}[c]{0.8 \textwidth}
            \includegraphics[width=\linewidth]{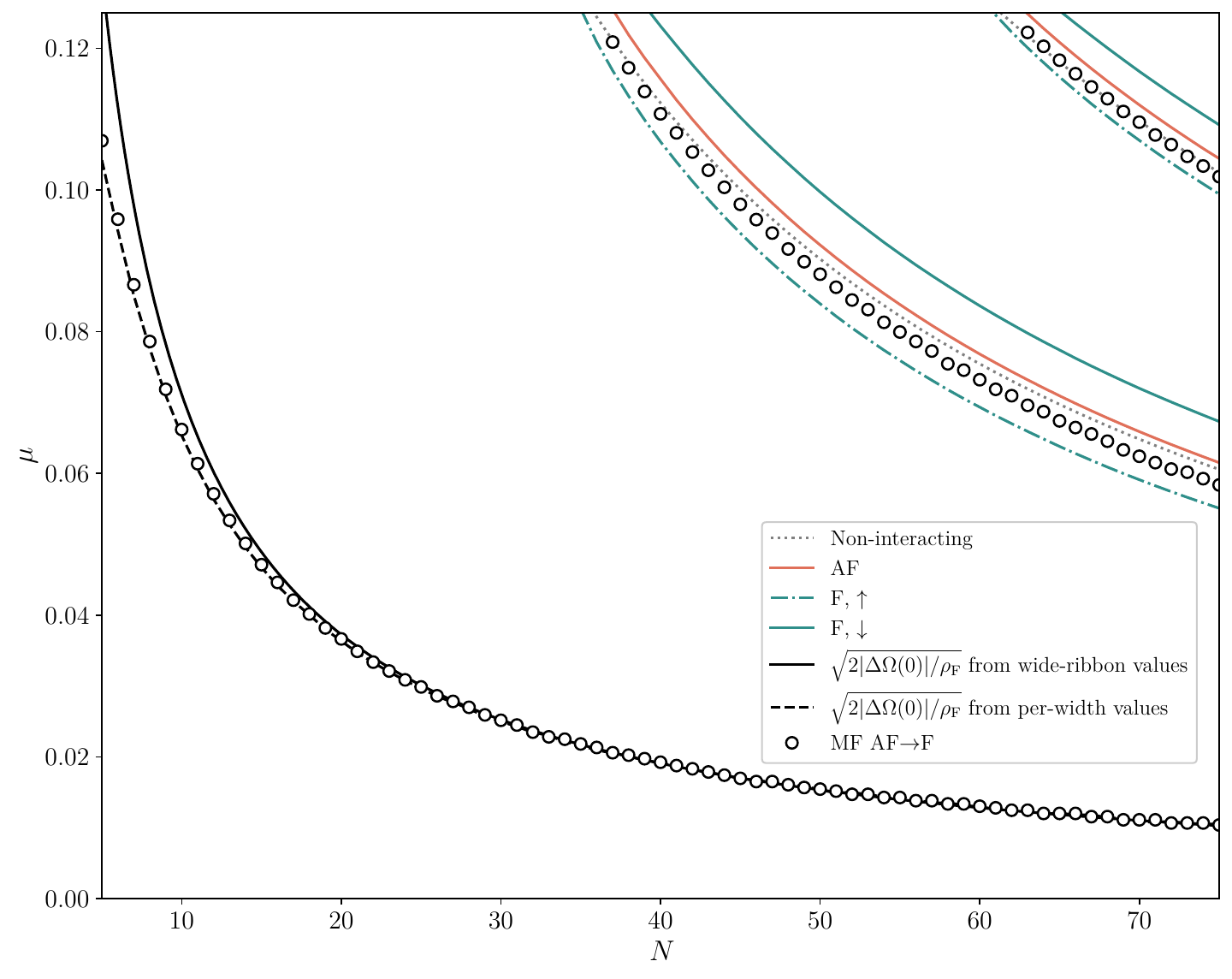}
        \caption{Onsets of the F regions as a function 
of the number of zigzag chains $N$, obtained from mean-field theory (circles) at $U=1.2$ and $T=\SI{0.1}{\kelvin}$. Bulk-driven onsets: minima of the first and 
second bulk subbands without interactions (gray dotted), and from the effective 
model in AF order (orange) and in F order (green) for the lower (dash-dotted) and upper 
(solid) spin branch. Edge-driven onset: prediction 
$\mu_c = \sqrt{2|\Delta\Omega(0)|/\rho_\mathrm{F}}$, evaluated with the values of 
$\Delta\Omega(0)$ and $\rho_\mathrm{F}$ for each width (black dashed) and with their 
wide-ribbon values (black solid), which yields $\mu_c \propto (N+1)^{-1}$. All 
predictions are defined only for integer $N$ and are interpolated between them for 
clarity.}
        \label{fig:phase_diagram_shape}
    \end{minipage}
\end{figure}

In the phase diagram in \cref{main-fig:phase_diagram_with_bulk} of the main text, the boundaries of the F regions follow curves $\mu \propto W^{-1}$, whereas the chemical potential at which magnetic order is lost is independent of the width $W$. In this section, we connect both observations to the electronic structure. We first recall the $W^{-1}$ scaling of the non-interacting subbands~\cite{brey2006electronicstatesgraphene}. 
Building on this and using the effective model, we show that the onsets of the bulk-driven F regions are tied to the spin-split bulk subband minima. 
In contrast, the onset of the edge-driven F region cannot be pinned to a feature of the band structure, since it lies inside the AF band gap. 
It instead requires an energetic consideration: the F order becomes the ground state once filling its gapless bands lowers its energy by more than the advantage of the AF order at half filling. 
In \cref{fig:phase_diagram_shape}, we compare the predicted onsets with those obtained from full mean-field calculations. Finally, we attribute the width-independent loss of magnetic order to the localization of the edge states, which implies a growing number of transitions with increasing ribbon width. \medskip

Near the Dirac points, the subbands of the nearest-neighbor tight-binding model of a zigzag ribbon are described by the Dirac equation with zigzag boundary conditions~\cite{brey2006electronicstatesgraphene}. Its bulk solutions are given by $k = q \cot (qL)$ and $\varepsilon = (\hbar v_\mathrm F / L) x / |\sin x|$, where now $k$ is the momentum along the ribbon measured relative to the Dirac point and $x = qL$ is the scaled wave number, with $n \pi < x < (n+1) \pi$ for the $n$-th subband~\cite{brey2006electronicstatesgraphene,wurm2009interfacesgraphenenanoribbons}. The Fermi velocity is given by $\hbar v_\mathrm F = \sqrt{3} \, ta / 2$, where $a$ is the lattice constant of graphene. 
The effective width $L = (N+1) \sqrt{3} \, a/2$ is set by the condition that the tight-binding wave function vanishes on the fictitious chains at $0$ and $N+1$~\cite{wakabayashi2010electronicstatesgraphene,saroka2017opticalselectionrules} and relates to the ribbon width $W = \sqrt 3 \, Na /2$ as $L = W + \sqrt 3 \, a / 2$, so that $L^{-1} \approx W^{-1}$ for wide ribbons. Therefore, the energy scale is $\hbar v_\mathrm F / L = t / (N+1)$. All subband energies take the form 
\begin{equation}
    \varepsilon_n(k) = f_n(kL) \, \frac{t}{N+1},
\end{equation}
with universal functions $f_n(kL) = x / |\sin x| \big|_{kL = x \cot x}$. Minimizing with respect to $x$ gives $x_n = \tan x_n$, so that all bulk subband minima lie at $kL = 1$, with energies 
\begin{equation}
\label{eq:tb_analytic}
    \varepsilon_n^{\min} = \sqrt{1 + x_n^2} \, \frac{t}{N+1}.
\end{equation}
Their spacing quickly approaches $\pi t / (N+1)$ and the $L^{-1} \propto (N+1)^{-1}$ scaling is a direct consequence of the linear dispersion relation of graphene in the vicinity of the Dirac points~\cite{brey2006electronicstatesgraphene,wakabayashi2010electronicstatesgraphene}. In \cref{fig:phase_diagram_shape}, we show the minima of the first and second non-interacting bulk subbands, \cref{eq:tb_analytic}, as dotted gray lines. The onsets of the bulk-driven F regions closely follow these minima, sitting slightly below them. To explain this offset, we take the interaction-induced spin splitting of the bulk subbands in F order into account.  

We proceed by correcting the non-interacting energies with the effective model of the main text, evaluated with the self-consistent densities. Its energies, \cref{main-eq:eff_energies} of the main text, depend on the overlaps $\Delta_m$ and $\Delta_n$ and the effective coupling $t_\mathrm{eff}$, given in \cref{main-eq:overlaps} of the main text. As shown in \cref{supplement:wavefunction}, a bulk state at the subband minimum is extended across the ribbon, so that its normalized weight on each row scales as $|\psi_p(j)|^2 \propto L^{-1}$.
The spin density, in contrast, is concentrated within a few rows of each edge, with an essentially width-independent profile. Both $\Delta_m$ and $t_\mathrm{eff}$ are therefore dominated by the edge rows and scale as $L^{-1}$, like the non-interacting energy $\varepsilon_0$. The same $L^{-1}$ scaling has been proposed and numerically confirmed for the exchange potential of the edge subbands close to the Dirac points~\cite{jung2009theoryinteredgesuperexchange}.
$\Delta_n$ contains the constant $U/2$ from half filling, which is absorbed in our energy reference (see main text). Its remaining part decreases as $L^{-2}$, since the added charge per unit cell is itself proportional to $L^{-1}$, and a bulk state samples it with a weight of order $L^{-1}$ per row. The effective model energies at the bulk subband minima, relative to $U/2$, thus scale as $L^{-1}$. They are shown in \cref{fig:phase_diagram_shape} for the first and second bulk subbands. 
The lower spin-split minimum of the F order lies below the spin-degenerate minimum of the AF order. Once the Fermi level reaches it, the F order can occupy additional states that are not yet available in the AF order. The F order becomes the ground state once the energy reduction by filling its lower spin-split subband outweighs the advantage of the AF order. The onsets of the F regions therefore lie systematically above the lower spin-split minimum, but below the AF minimum, beyond which additional bulk states are occupied in the AF order as well. 
Since both minima scale as $L^{-1} \propto (N + 1)^{-1}$, so do the onsets of the bulk-driven F regions. \medskip

The initial edge-driven transition does not follow 
the Fermi level crossing of a particular band. Instead, it lies inside the AF band gap, which itself scales as $L^{-1}$~\cite{son2006energygapsgraphene,jung2009theoryinteredgesuperexchange}. Doping has been argued to favor the gapless F order, since added electrons in AF order must overcome the band gap~\cite{jung2009carrierdensitymagnetism}. Similar to the Clogston--Chandrasekhar limit of superconductivity~\cite{clogston1962upperlimitcritical,chandrasekhar1962notemaximumcritical}, a gapped state with an energy advantage competes with a gapless one. We therefore compare their grand potentials directly to obtain the onset of the edge-driven F region in $\mu$. For any self-consistent mean-field solution $\mathrm d \Omega / \mathrm d \mu = -(2N+ Q)$ holds per unit cell, since $\Omega$ is stationary with respect to the charge and spin densities. Here, $2N$ is the number of electrons at half filling, the same for AF and F order, and $Q$ denotes the number of electrons relative to half filling. Integrating from half filling yields 
\begin{equation}
    \Delta \Omega (\mu) = \Delta \Omega(0) + \int_0^\mu \mathrm d \mu^\prime \, (Q_\mathrm F (\mu^\prime) - Q_\mathrm{AF} (\mu^\prime)),
\end{equation}
with $\Delta \Omega = \Omega_\mathrm{AF} - \Omega_\mathrm F$. At half filling, the AF order is favored and has an energy advantage $\Delta \Omega < 0$. Inside the AF gap, the AF order cannot accommodate additional electrons, such that $Q_\mathrm{AF}=0$. In contrast, the charge of the gapless F order grows linearly as $Q_\mathrm{F} \approx \rho_\mathrm{F} \mu$. Here, $\rho_\mathrm{F}$ is the density of states (DOS) in F order at the Fermi level per unit cell, summed over both spins. The DOS is expected to be width-independent, since at half filling the F edge subbands near the Fermi level take the same scaling form as the non-interacting subbands, a universal function of $kL$ times $L^{-1}$~\cite{jung2009theoryinteredgesuperexchange}, so that their slopes do not depend on the width. We assume this holds at nonzero $\mu$, since the F bands cross the Fermi level with finite slopes and have no extremum before the transition at $\mu_c$. We obtain the DOS as the slope of the self-consistent charge $\rho_\mathrm{F} = \mathrm{d} Q_\mathrm F / \mathrm d \mu$, which includes the response of the self-consistent densities. The F order becomes the ground state once its energy reduction compensates the advantage of the AF order, yielding the condition $\frac{1}{2} \rho_\mathrm{F} \mu_c^2 = |\Delta \Omega(0)|$. The edge-driven onset is thus predicted to appear at 
\begin{equation}
\label{eq:edge_onset}
    \mu_c = \sqrt{\frac{2 |\Delta \Omega(0)|}{\rho_\mathrm{F}}}.
\end{equation}
The energy advantage $|\Delta \Omega (0)|$ of the AF order at half filling is set by the inter-edge superexchange and decreases as $L^{-2}$~\cite{jung2009theoryinteredgesuperexchange}. \Cref{eq:edge_onset} then yields $\mu_c \propto L^{-1} \propto (N+1)^{-1}$. The corresponding critical doping $Q_\mathrm{F}(\mu_c) \approx \rho_\mathrm F  \mu_c \propto L^{-1}$ is consistent with the inverse width dependence of the critical doping reported previously~\cite{jung2009carrierdensitymagnetism}, which has also been obtained analytically from the doping dependence of the magnetic edge moments~\cite{bhowmick2013sensoryorganlikeresponsedetermines}.
\Cref{fig:phase_diagram_shape} compares the predicted onsets $\mu_c$ (solid and dashed black lines), evaluated with $|\Delta \Omega(0)|$ and $\rho_\mathrm F$ from the mean-field results, with the onsets from the self-consistent calculations (circles). Evaluated with the per-width values, the square-root formula reproduces these onsets for all ribbons. The energy balance with a linear $Q_\mathrm{F}$ thus determines the edge-driven onset. For wide ribbons, $\rho_\mathrm{F}$ and $C = (N+1)^2 |\Delta \Omega(0)|$ approach constant values. Using these values, the square-root formula reduces to $\mu_c = \sqrt{2C / \rho_\mathrm{F}}\,(N+1)^{-1}$, which describes the onset well for wide ribbons and demonstrates the $L^{-1}$ scaling of the edge-driven transition. In narrow ribbons, it slightly overestimates the onsets, since the asymptotic values have not yet been reached, consistent with the deviation of the superexchange energy from its $L^{-2}$ law in narrow ribbons~\cite{jung2009theoryinteredgesuperexchange}. \medskip

In contrast to the onsets of the F regions, the chemical potential $\mu_\mathrm{P}$ at which magnetic order is lost does not depend on the width. In ZGNRs, the magnetic moments at the edges originate from the edge states at momenta between the Dirac points and the zone boundary. In the wide-ribbon limit, their decay length is essentially set by the momentum $k$ alone~\cite{fujita1996peculiarlocalizedstate,wakabayashi2010electronicstatesgraphene}. Since it does not depend on the width, the weight of the edge states on the edge rows remains of order one, and so does the spin density (see \cref{fig:magnetic_orders,fig:wavefn_profiles}). The interaction-induced splitting of the formerly flat bands, given by $\Delta_m$ in F order and by $t_\mathrm{eff}$ in AF order,  is therefore set by the interaction strength $U$ and approximately independent of the width, in contrast to the bulk states, for which both decrease as $L^{-1}$. The magnetic order is lost once $\mu$ approaches the top
of the upper spin branch of the edge subbands, where most edge states of both
spins are occupied and the spin imbalance underlying the magnetic order
vanishes. Since this band top is set by the width-independent splitting, $\mu_\mathrm{P}$ is essentially width-independent. \medskip

In summary, the onsets of all F regions decrease as $L^{-1}$, whereas $\mu_\mathrm{P}$ remains fixed. For the bulk-driven regions, this follows from their connection to the spin-split bulk subband minima, and for the edge-driven region from the balance between the energy reduction of the gapless F order, set by a width-independent DOS $\rho_\mathrm{F}$, and the AF advantage $|\Delta \Omega(0)| \propto L^{-2}$ at half filling. Both ultimately reflect the linear dispersion of graphene in the vicinity of the Dirac points. Bulk-driven F regions therefore appear only once the ribbon is wide enough for the lowest spin-split bulk subband minimum to fall below $\mu_\mathrm P$, and their number increases linearly with the width. 

\subsection{Phase diagram without bulk subbands and AF--F grand potential difference}
\label{supplement:AF_F_difference}

In this section, we present supplemental results for the parameters used throughout the main text, $U=1.2$ and $T=\SI{0.1}{\kelvin}$. \Cref{fig:phase_diagram_without_bulk} shows the phase diagram without contributions of the bulk subbands above the edge subbands, using the full self-consistent solutions. 
Removing the bulk subbands leaves only the edge-driven F region. The critical line, marked as a white, dash-dotted line, follows the boundary above which the full phase diagram deviates from the one without bulk subbands, so that above it the magnetic order is determined by the occupation of bulk states.

The two main competitors over a wide range of parameters are the AF and the F order. Since both solve the self-consistent equations over most of the parameter range, we compare them directly by their grand potential per unit cell, shown in \cref{fig:AF_F_difference}. The difference is largest in narrow ribbons and near half filling, where the AF order is most stable, and decreases with increasing chemical potential and width. 

\begin{figure}[htbp]
    {%
    \begin{minipage}[c]{0.45\linewidth}%
        \raggedright
        \panel{fig:phase_diagram_without_bulk}\\[0pt]
        \includegraphics[width=\linewidth]{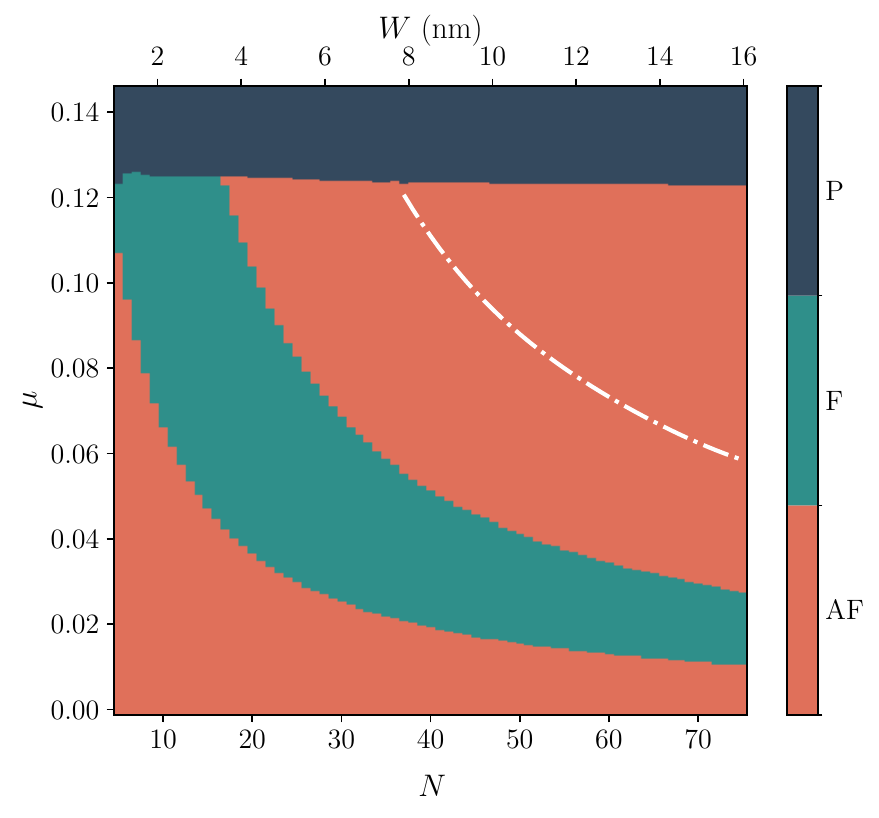}
    \end{minipage}\hfill%
    \raisebox{0.3em}{%
    \begin{minipage}[c]{0.505\linewidth}%
        \raggedright
        \panel{fig:AF_F_difference}\\[0pt]
        \includegraphics[width=\linewidth]{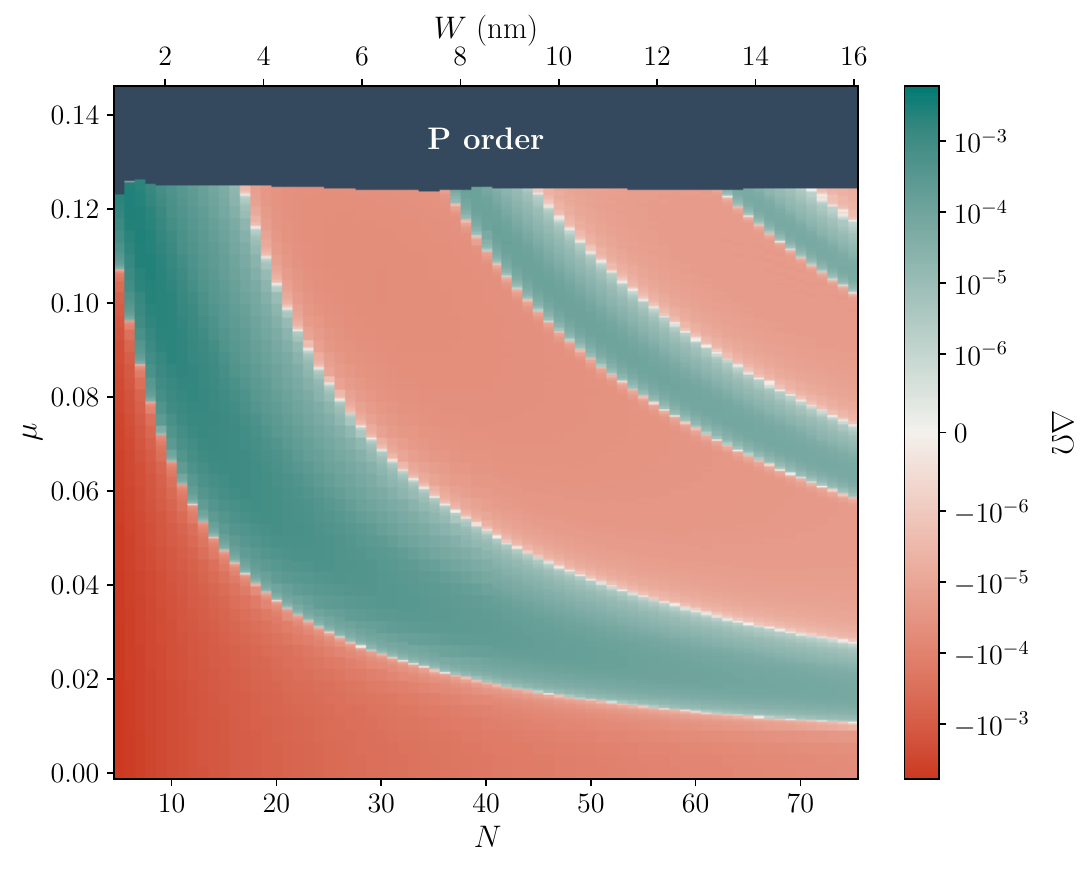}
    \end{minipage}%
    }%
    \par}

    \vspace{-0.4cm}
    \caption{Results obtained at $U=1.2$ and $T = \SI{0.1}{\kelvin}$. \textbf{a}, Phase diagram as in \cref{main-fig:phase_diagram_with_bulk} of the main text, but evaluated without the energy contribution of the bulk subbands above the edge subbands, using the full self-consistent solutions. The white, dash-dotted line marks the critical line. \textbf{b}, Difference in grand potential between AF and F order. The color scale shows the grand potential difference per unit cell $\Delta \Omega = \Omega_\mathrm{AF} - \Omega_\mathrm{F}$, such that the ground state is F ordered for $\Delta \Omega > 0$ (green) and AF ordered for $\Delta \Omega < 0$ (red). In the P region, neither AF nor F order is stable, so that no difference is shown.}
    \label{fig:phase_diagram_details}
\end{figure}

\subsection{Room temperature and increased interaction strength}
\label{supplement:results_U1p20_T300K}

\begin{figure}[htbp]%
    {
    \begin{minipage}[c]{0.45\linewidth}%
        \raggedright
        \panel{fig:phase_diagram_Ut1p20_T300K}\\[0pt]
        \includegraphics[width=\linewidth]{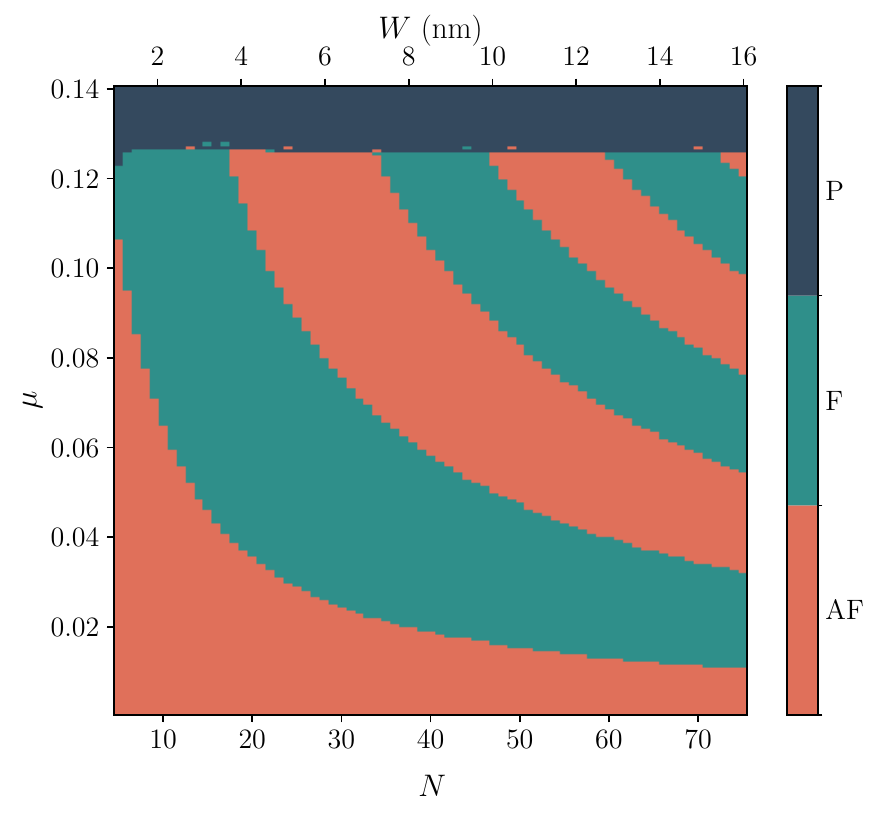}
    \end{minipage}\hfill%
    \raisebox{0.3em}{
    \begin{minipage}[c]{0.505\linewidth}%
        \raggedright
        \panel{fig:AF_F_difference_Ut1p20_T300K}\\[0pt]
        \includegraphics[width=\linewidth]{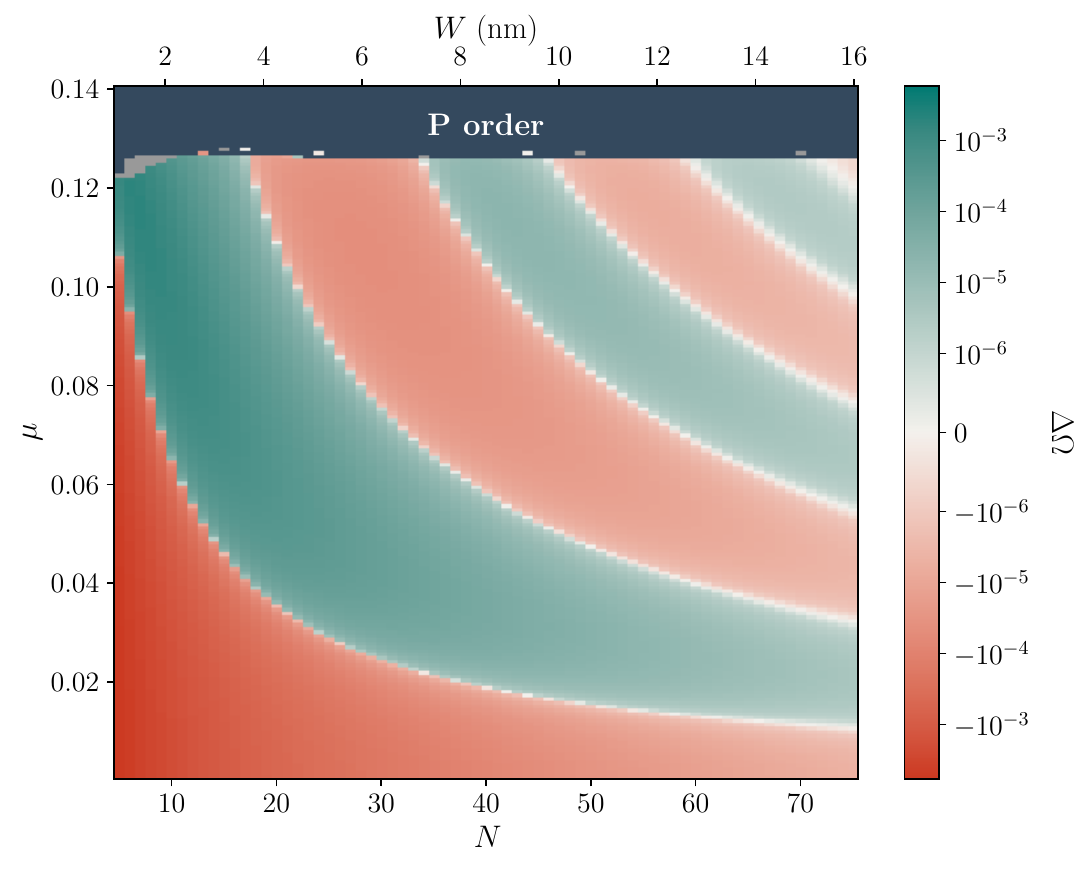}
    \end{minipage}
    }
\par}

    \vspace{-0.4cm}
    \caption{Results obtained at $U=1.2$ and $T = \SI{300}{\kelvin}$. \textbf{a}, Phase diagram depending on the chemical potential $\mu$ and the width. The magnetic orders are color-coded as shown in the colorbar. 
            Compared to the low-temperature phase diagram in \cref{main-fig:phase_diagram_with_bulk} of the main text, the F regions widen slightly. \textbf{b}, Difference in grand potential between AF and F order. 
            The color scale shows the grand potential difference per unit cell $\Delta \Omega = \Omega_\mathrm{AF} - \Omega_\mathrm{F}$, such that the ground state is F ordered for $\Delta \Omega > 0$ (green) and AF ordered for $\Delta \Omega < 0$ (red). In the P region, neither AF nor F order is stable, so that no difference is shown. Gray pixels mark parameters for which either the AF or the F solution is missing. The energy difference between AF and F order is smaller than at low temperature, shown in \cref{fig:AF_F_difference}.}
    \label{fig:results_Ut1p20_T300K}
\end{figure}

In the main text, we present low-temperature results obtained at $T = \SI{0.1}{\kelvin}$, which are well suited for discussing the emergence of bulk-driven transitions. Here, we show the phase diagram and the grand potential difference between AF and F order at $T = \SI{300}{\kelvin}$ in \cref{fig:results_Ut1p20_T300K}. Within mean-field theory, the magnetic order persists at room temperature, consistent with previous work~\cite{magda2014roomtemperaturemagneticorder,chen2017widthtunedmagneticorder}. Compared to the low-temperature results in \cref{main-fig:phase_diagram_with_bulk} of the main text and in \cref{fig:AF_F_difference}, the F regions broaden and the magnitude of the energy difference decreases overall.

\begin{figure}[htbp]%
    {
    \begin{minipage}[c]{0.45\linewidth}%
        \raggedright
        \panel{fig:phase_diagram_Ut2p00_T300K}\\[0pt]
        \includegraphics[width=\linewidth]{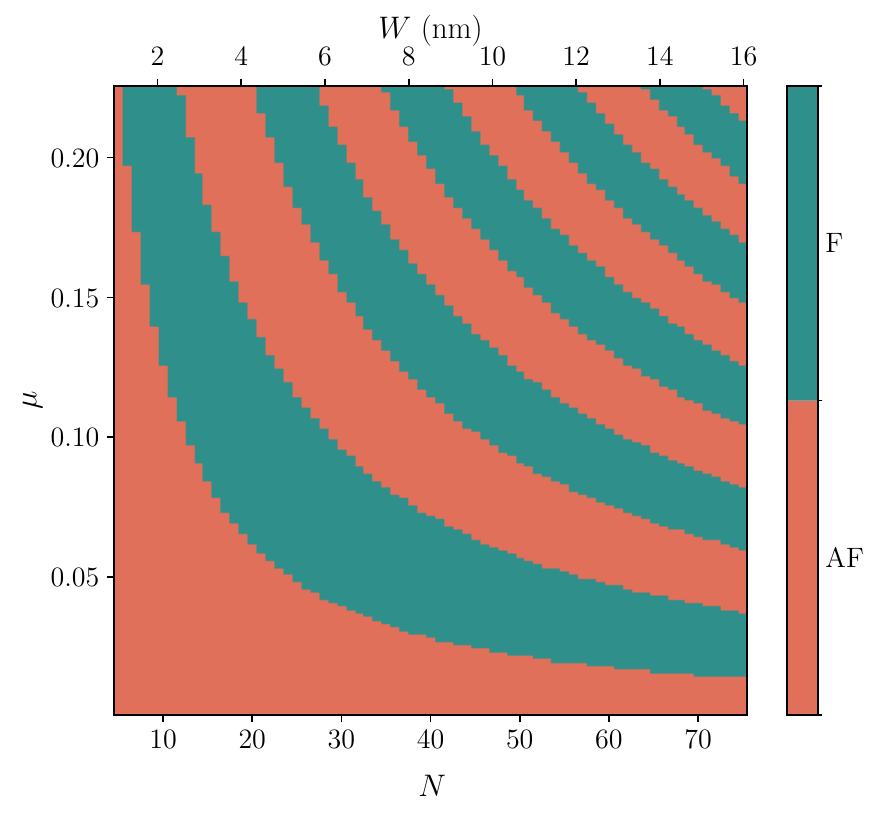}
    \end{minipage}\hfill
    \raisebox{0.3em}{
    \begin{minipage}[c]{0.505\linewidth}%
        \panel{fig:AF_F_difference_Ut2p00_T300K}\\[0pt]
        \includegraphics[width=\linewidth]{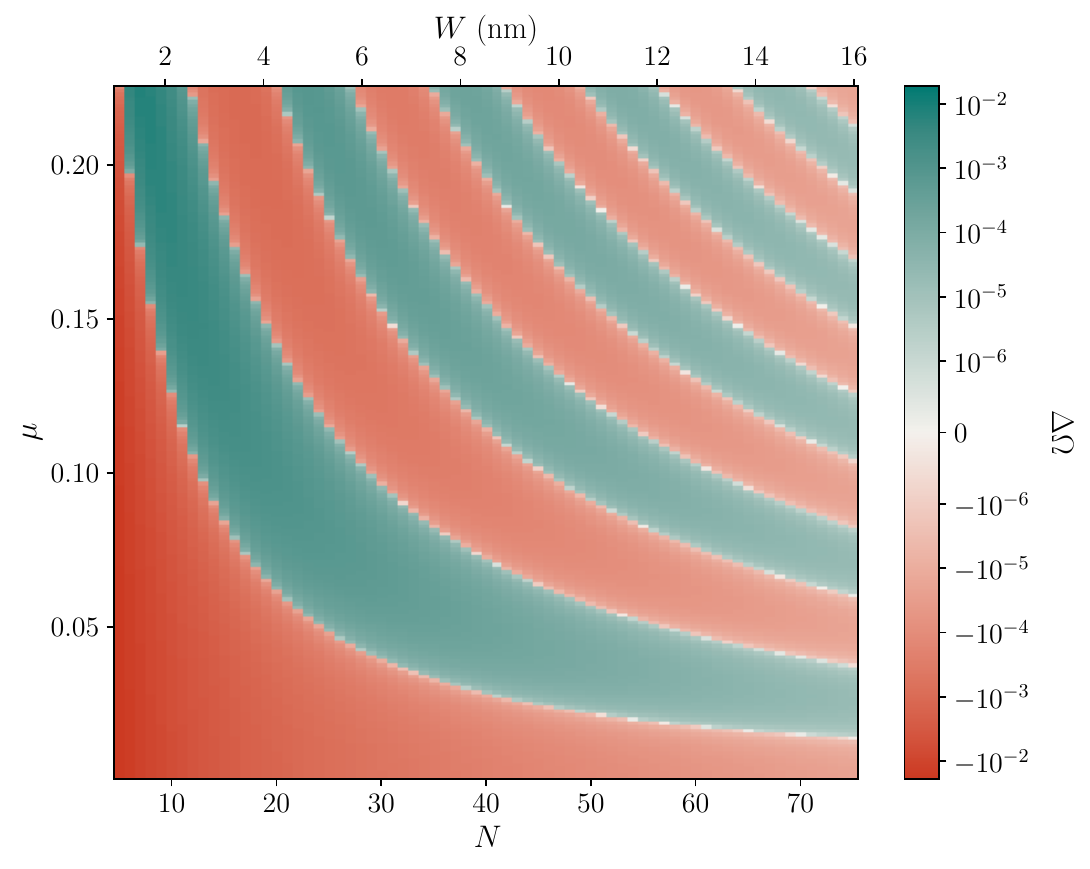}
    \end{minipage}
    }
    \par}

    \vspace{-0.4cm}
    \caption{Results obtained at $U=2.0$ and $T = \SI{300}{\kelvin}$. \textbf{a}, Phase diagram depending on the chemical potential $\mu$ and the width. The magnetic orders are color-coded as shown in the colorbar. 
    Compared to the results for $U=1.2$, shown in \cref{fig:phase_diagram_Ut1p20_T300K}, more transitions between AF and F order occur at larger chemical potentials. \textbf{b}, Difference in grand potential between AF and F order. 
    The color scale shows the grand potential difference per unit cell $\Delta \Omega = \Omega_\mathrm{AF} - \Omega_\mathrm{F}$, such that the ground state is F ordered for $\Delta \Omega > 0$ (green) and AF ordered for $\Delta \Omega < 0$ (red). 
    Compared to \cref{fig:AF_F_difference_Ut1p20_T300K}, the larger interaction strength increases the energy difference between the two orders and extends the magnetic order to larger $\mu$.}
    \label{fig:results_Ut2p00_T300K}
\end{figure}

Furthermore, we present results for a stronger interaction, obtained at $U=2.0$ and $T =\SI{300}{\kelvin}$ in \cref{fig:results_Ut2p00_T300K}.
Compared to $U=1.2$ (\cref{fig:results_Ut1p20_T300K}), the magnetic order extends to larger chemical potentials and the energy difference between AF and F order increases. In wide ribbons, additional bulk-driven F regions appear at large chemical potentials, since the splitting of the edge subbands, which sets $\mu_\mathrm{P}$, grows with $U$, so that more bulk subband minima fall below it (\cref{supplement:phase_diagram_discussion}). 
This is in qualitative agreement with Ref.~\cite{chen2017widthtunedmagneticorder}.

\subsection{Scanning tunneling spectroscopy}
\label{supplement:STS}
In this section, we relate characteristics of the band structures of AF and F order to their features in scanning tunneling spectroscopy (STS) spectra and outline how an STS measurement can link the bulk-driven transitions to the bulk subband minima. We show that the minima of the spin-split F bulk subbands appear as double peaks in the differential conductance, whereas the spin-degenerate AF order yields single peaks. The positions of the peaks mark the minima relative to zero bias. Their shape, together with the gap between the edge subbands, identifies the order. Recording spectra while 
tuning $\mu$ by a gate would thus show whether the order changes as $\mu$ reaches a subband minimum. 

\begin{figure}[htbp]
        \begin{minipage}{0.65\linewidth}
            \raggedright
            \panel{fig:dIdV_row_dependence}\\[0pt]
            \includegraphics[width=\linewidth]{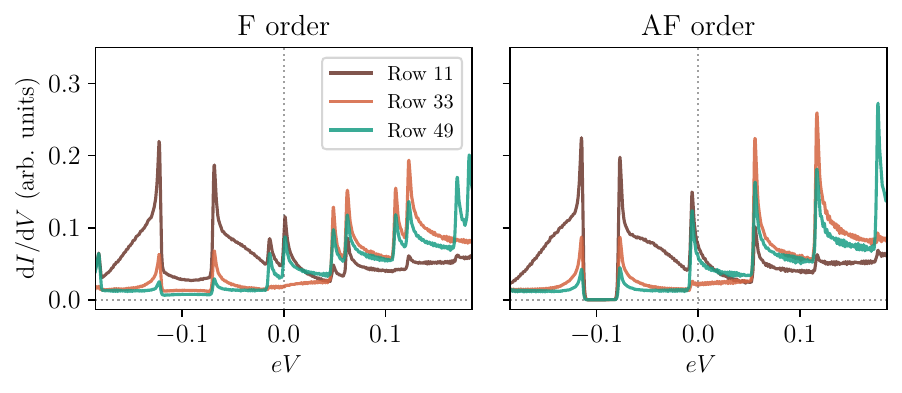}
            \hfill
            \panel{fig:dIdV_temperature}\\[0pt]
            \includegraphics[width=\linewidth]{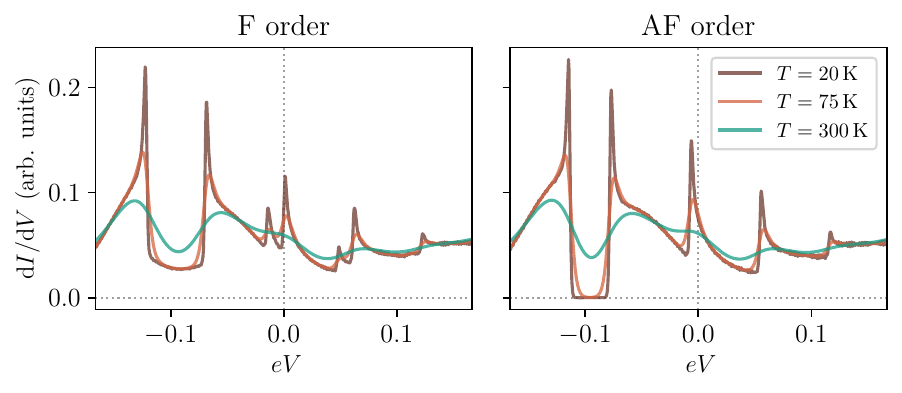}
            \caption{$\mathrm{d}I/\mathrm{d}V$ spectra of a \mbox{50-ZGNR} at $U=1.2$ and $\mu = 0.1$, for F order (left) and AF order (right). \textbf{a}, Spectra on rows $11, 33,$ and $49$, counted from the edge, at $T = \SI{20}{\kelvin}$. The peaks of the edge subbands and the lowest bulk subbands are most pronounced near the edges, whereas the peaks of higher bulk subbands grow toward the center of the ribbon. 
                    \textbf{b}, Spectra on row $11$ at $T = \SIlist{20;75;300}{\kelvin}$. At low temperature, the double peaks resulting from the spin splitting of the bulk subband minima in F order are resolved. With increasing temperature, thermal broadening merges them into single peaks, until F and AF spectra can no longer be distinguished.}
            \label{fig:dIdV_dependences}
            \par
        \end{minipage}
\end{figure}

Within the Tersoff--Hamann approximation of Bardeen's tunneling formalism \cite{bardeen1961tunnellingmanyparticlepoint,tersoff1983theoryapplicationscanning,tersoff1985theoryscanningtunneling}, which assumes an $s$-wave tip with a constant density of states and energy-independent tunneling matrix elements, the differential conductance $\mathrm d I / \mathrm{d} V$ at bias $V$ is proportional to the local density of states (LDOS) $\rho_j$ of the sample at the tip position on row $j$, thermally broadened by the derivative of the Fermi function $f$~\cite{fischer2007scanningtunnelingspectroscopy}: 
\begin{equation}
    \frac{\mathrm{d} I}{\mathrm d V} (V) \propto \int_{- \infty}^\infty \mathrm d \varepsilon \, \rho_j(\varepsilon)\left[-\frac{\mathrm d f (\varepsilon - \mu - eV)}{\mathrm d \varepsilon} \right].
\end{equation} 
We evaluate the LDOS directly on a single atomic row, neglecting both the decay of the wave functions into the vacuum and any mixing of signals from neighboring rows. The spectra in \cref{main-fig:dIdV_measurement} of the main text and in \cref{fig:dIdV_dependences} thus represent an idealized setting. 

When $\mu$ lies within the bulk subbands, the ribbon is metallic irrespective of the magnetic order. In AF order, however, the gap between the two edge subbands persists. It is merely shifted below the Fermi level and still appears as a region of vanishing $\mathrm dI / \mathrm dV$, corresponding to a flat region in the $I(V)$ curve, as measured at low doping, where the gap encloses zero bias~\cite{magda2014roomtemperaturemagneticorder}. In F order, by contrast, $\mathrm{d}I / \mathrm dV$ remains finite in this range, and the $I(V)$ curve increases approximately linearly~\cite{magda2014roomtemperaturemagneticorder}. The gap thus remains a signature of the magnetic order even in the metallic regime, as long as it exceeds the thermal broadening. Moreover, the spin splitting of the bulk subbands in the F order yields double peaks in the spectrum. Within the effective model, the splitting of a double peak equals $2|\Delta_m|$ at the corresponding subband minimum, as
\cref{main-eq:eff_energies} of the main text shows. Since $\Delta_m$ decreases as
$L^{-1}$ (\cref{supplement:phase_diagram_discussion}), the double peaks move
closer together in wider ribbons. As the peaks mark the subband minima
relative to the Fermi level, spectra recorded while tuning $\mu$ would show
directly whether the spectra switch between the single and double peaks as $\mu$ crosses the subband minima, linking the bulk-driven
transitions to the bulk subbands.

The relative peak heights depend on the tip position, as shown in \cref{fig:dIdV_row_dependence}, such that resolving a particular double peak requires a suitable measurement position. Furthermore, resolving the double peaks requires low temperatures, since thermal broadening merges them into single peaks with increasing temperature, as shown in \cref{fig:dIdV_temperature}. Besides thermal broadening, the instrumental broadening, for example due to the lock-in 
modulation, has to remain below the splitting. Modulation amplitudes below 
$1\,\mathrm{mV}$ (rms) have been used for spin-resolved STS of graphene 
nanoribbons~\cite{brede2023detectingspinpolarizationedge}. The requirements on the substrate are discussed in the main text. For ZGNRs embedded in hBN, the boron and nitrogen edge termination renders the AF order half-semimetallic~\cite{tepliakov2023dirachalfsemimetallicityantiferromagnetism}, which lifts the spin degeneracy of the bands, so that the single peaks of the AF order may split as well.

\clearpage
\bibliography{references_abbrev}